\documentclass[12pt]{article}
\usepackage[margin=1in,letterpaper]{geometry}
\usepackage{amsmath,amssymb,amsthm}
\usepackage{mathptmx}
\usepackage{setspace}
\usepackage{url}

\newtheorem{theorem}{Theorem}
\newtheorem{lemma}{Lemma}
\newtheorem{proposition}{Proposition}
\newtheorem{corollary}{Corollary}
\theoremstyle{definition}
\newtheorem{definition}{Definition}

\newtheorem{assumption}{Assumption}

\begin{document}
\doublespacing
\raggedright
\setlength{\parindent}{2em}

\begin{center}
{\Large\bf Bounding the Population Missed by a Census and an Administrative List, Using a Post-Enumeration Survey with
Non-response}

\vspace{0.75em}
{\large Siu-Ming Tam\\ Tam Data Advisory Pty Ltd}
\end{center}

\section*{Abstract}

Census coverage is often measured by linking the census to an administrative list and using a post-enumeration
survey to estimate the people missed by both. Two estimators extend the census--list dual-system estimate. One multiplies this estimate by the estimated census-by-list odds
ratio using survey respondents; the other, the triple-system estimator, treats the survey as a third list. They rest on different models and often
disagree. We treat the survey as what it is, a
probability sample with non-response, rather than as a list. The two estimators are then correct under different
assumptions about survey response, and neither assumption requires the survey to be independent of the census or of
the list. The two assumptions are members of one family, and the response rate
that the family attributes to the people missed by both sources changes monotonically along it. It follows that if
the true response mechanism lies between the two assumptions, the number missed by both lies between the two
estimates, and the data show which estimate is the lower one. Because the data cannot tell which member of the family
holds, a range is the most they can give. The triple-system estimator equals the first multiplied by a factor that has a
simple closed form, which gives the width of the range directly. We show how survey weights that use an observed
variable can remove part of the non-response bias under a condition much weaker than independence, and we give an
interval that covers the range. A simulation shows that either end of the range can fail when the people hardest to
count are also the hardest to list and to interview, and which end fails depends on the size of that group. An
application to a synthetic Indigenous population, by state, illustrates the method.

\section*{Statement of Significance}

When a census is checked against an administrative list and a follow-up survey, statisticians must estimate how many
people were missed by all three. Two standard methods are used, and they often disagree. We show what each assumes
about who answers the survey; the data cannot tell which is right. We prove that under a broad condition the true
number lies between the two answers, that the data show which is lower, and that the gap has a simple formula.
Statistical agencies can therefore publish a range that reflects model uncertainty, with an interval that also
accounts for sampling error, instead of choosing one method on faith. We also prove that survey weights based on an
observed characteristic can remove part of the bias, show when the range can fail, and show that a national
adjustment applied to a state can be badly wrong.

\medskip\noindent\textbf{Keywords:} Capture--recapture; Census coverage; Dual-system estimation; Non-ignorable
non-response; Partial identification; Triple-system estimation.

%==================================================================================================================
\section{Introduction}

National statistical offices measure census undercount with a post-enumeration survey (PES), and increasingly with an
administrative list as well. In Australia, the census is linked to an administrative list, the Person Linkage Spine,
and the PES is used to estimate the people missed by both. Linking the census and the list gives three of the four
cells of the census $\times$ list table, those counted by both, by the census only and by the list only. The fourth
cell, the people missed by both, $N_{00}$, is unknown, and the PES is the only source that reaches it.

Two estimators of $N_{00}$ are in use. The first, which we call the PES-adjusted Census and Supplementary-list
(PACeS) estimator, multiplies the dual-system estimate from the two lists by the estimated census $\times$ list odds ratio using
the PES respondents. It is the ``$k_2$'' estimator of Zaslavsky and Wolfgang (1990, 1993) and the conditional
odds-ratio estimator of Griffin (2014). The second is the triple-system estimator (TSE), which treats the PES as a
third list and fits the log-linear model without a three-factor interaction (Fienberg 1972; Darroch, Fienberg,
Glonek and Junker 1993). Zaslavsky and Wolfgang (1993, Table~4) report both for four post-strata in each of two
sampling groupings; in all eight columns the TSE is the larger. They treat the TSE as a ``plausible high'' value. Why
the order holds, and when it fails, has not been explained.

This paper explains it. The key step is to treat the PES as what it is: a design-weighted probability sample of the
whole population, subject to non-response, rather than a list. The design weights remove the sampling, so what is
left is response, and every estimator of $N_{00}$ rests on an assumption about how the response rate of the people
missed by both sources relates to the response rates in the three listed cells. That rate cannot be estimated,
because the non-respondents in that cell are not known to exist.

Our contributions are as follows.
\begin{enumerate}
  \item Each estimator is consistent under a condition on PES response alone: response probabilities multiply across
  census and list status for the PACeS estimator, and response odds multiply for the TSE. Neither condition requires
  the PES to be independent of the census or of the list (Section~3).
  \item The two conditions are the members $\lambda=0$ and $\lambda=1$ of a one-parameter family, and the response
  rate that the family extrapolates to the missed cell is monotone in $\lambda$ (Section~4).
  \item Hence, if the response mechanism lies between the two, $N_{00}$ lies between the two estimators, a range
  we call the bracket, and the data decide which is its lower end. Since $\lambda$ is not identified, the bracket is
  the most the data can give.
  \item The TSE equals the PACeS estimator multiplied by a transfer factor with a closed form, which gives the
  width of the bracket and places the list dual-system estimator, the PACeS estimator and the TSE in one chain. To
  our knowledge this has not been stated before.
  \item When response depends on a variable observed in the PES, such as labour-force status, the weights of the
  predicted-value regression (PREG) estimator of Chipperfield, Brown and Bell (2017) can be applied before the PACeS estimator, under a condition much weaker than
  theirs, including when the census records the variable differently (Section~5).
\end{enumerate}
A simulation shows that the bracket is conditional when heterogeneity is correlated, that is, when the people hardest
to count are also the hardest to list and to interview: either end can fail, and which one fails depends on the size
of that group (Section~6). Section~7 applies the
method by state to a synthetic population calibrated to the Australian Indigenous population.

The hull of the two confidence intervals that we recommend is the interval of Horowitz and Manski (2000), as used by
Dulce Rubio and Kennedy (2024). Greenfield and Tam (1976) placed the cell missed by two lists between the independence estimate and the estimate under an assumed correlation between the lists, with the data deciding which end is lower. Bounding a population size by bounding a dependence parameter is also done by Sun,
Van Baelen, Plettinckx and Crawford (2023) and by Dulce Rubio and Kennedy (2024), but there the analyst chooses the
bounds; here both ends are estimated from the PES, and both are estimators already in use. Earlier work that includes
a sample among the sources enters it as a list: Zaslavsky and Wolfgang (1993) with administrative lists collected in
a sample of areas, Graham, Varn, Hendtlass, Green and Richens (2024, Appendix~D) with ignorable non-response, and
Emmet, Benecha, Sartore and Craig (2024) with a survey independent of both lists and a response probability of one.
If the PES is independent of both lists, both conditions hold and the bracket has zero width; our results relax that
assumption.

Proofs of all results are in the Supplementary Material.

%==================================================================================================================
\section{Setting}

Consider one domain, such as the nation or a state. Each person is in one of four cells $(c,s)\in\{0,1\}^2$, where
$c=1$ if counted by the census and $s=1$ if on the list; we call $c$ the person's census status and $s$ their list
status. The cell counts are $N_{cs}$. Linkage gives $N_{11}$,
$N_{10}$ and $N_{01}$; $N_{00}$ is unknown. Let
\[
  \zeta=\frac{N_{11}N_{00}}{N_{10}N_{01}},\qquad D=\frac{N_{10}N_{01}}{N_{11}},\qquad\text{so that}\qquad N_{00}=\zeta D .
\]
$D$ is the dual-system estimate of $N_{00}$ from the two lists. It is known, and it is correct only if $\zeta=1$, that
is, if census and list capture are independent. Only $\zeta$ needs the PES. Since the listed counts are known, any
estimator $\widehat N_{00}$ of the missed cell gives the estimator $N_{11}+N_{10}+N_{01}+\widehat N_{00}$ of the
total, with the same error.

\paragraph{The PES.} The PES sample $\mathcal S$ is drawn under a probability design with design weights
$d_i=1/\pi_i$. Non-response is a second phase (Oh and Scheuren 1983; S\"arndal, Swensson and Wretman 1992,
chap.~15): given $\mathcal S$, person $i$ responds independently with probability $\rho_i>0$, which does not depend on
$\mathcal S$. The $\rho_i$ are unknown and may depend on census and list status and on anything else. We assume that
respondents are matched to the census and the list without error, so that their cell is known, and that the census
and the list are linked without error; Section~8 discusses linkage error. Let
\[
  \hat R_{cs}=\sum_{i\in\mathcal S\cap U_{cs}}d_iI_i
\]
be the design-weighted number of respondents in cell $(c,s)$, where $I_i$ indicates response and $U_{cs}$ is the
population in the cell, with no non-response adjustment. Then
\[
  \mathrm E(\hat R_{cs})=R_{cs}=N_{cs}\rho_{cs},\qquad \rho_{cs}=N_{cs}^{-1}\sum_{i\in U_{cs}}\rho_i , \tag{1}
\]
where $\rho_{cs}$ is the average response probability in the cell. For the three listed cells, $\hat
R_{cs}/N_{cs}$ estimates $\rho_{cs}$. For cell $00$ it cannot, because $N_{00}$ is unknown: a non-respondent in a
dwelling with no census or list record is not known to exist. Every estimator of $N_{00}$ therefore rests on an
assumption that links $\rho_{00}$ to $\rho_{11}$, $\rho_{10}$ and $\rho_{01}$. Non-response is not missing at random (Rubin 1976): whether a person responds may depend on their cell.

We use a hat for an estimator and the same symbol without a hat for its target, its probability limit. Under the
asymptotic framework of Isaki and Fuller (1982), with cells that do not vanish, response probabilities bounded away
from zero, bounded weights and a design-consistent Horvitz--Thompson estimator, $\hat R_{cs}/R_{cs}\to1$ in
probability (Supplementary Material, Section~S1). The respondent odds ratio
$\hat\zeta_R=\hat R_{11}\hat R_{00}/(\hat R_{10}\hat R_{01})$ therefore has target
\[
  \zeta_R=\frac{R_{11}R_{00}}{R_{10}R_{01}}=\zeta\,\psi,\qquad
  \psi=\frac{\rho_{11}\rho_{00}}{\rho_{10}\rho_{01}} . \tag{2}
\]
The interaction ratio $\psi$ compares response-rate ratios. The census response-rate ratio is the PES response rate
of census-missed people divided by that of census-counted people with the same list status: $\rho_{01}/\rho_{11}$ for
people on the list and $\rho_{00}/\rho_{10}$ for people not on it. The list response-rate ratio is the response rate of
people not on the list divided by that of people on it with the same census status: $\rho_{10}/\rho_{11}$ for the
census-counted and $\rho_{00}/\rho_{01}$ for the census-missed. Then
$\psi=(\rho_{00}/\rho_{10})/(\rho_{01}/\rho_{11})=(\rho_{00}/\rho_{01})/(\rho_{10}/\rho_{11})$, the ratio of the two
census response-rate ratios and equally of the two list response-rate ratios.

%==================================================================================================================
\section{The PACeS Estimator}

\begin{definition}\label{def:paces}
The PACeS estimator of $N_{00}$ is $\widehat N_{00}^{\mathrm P}=\hat\zeta_RD$.
\end{definition}

By (2), $\widehat N_{00}^{\mathrm P}$ converges to $\psi N_{00}$, so its relative bias is $\psi-1$, and it is
consistent if and only if
\[
  \rho_{11}\rho_{00}=\rho_{10}\rho_{01}. \tag{C$_0$}
\]
Equivalently, the two census response-rate ratios of Section~2 are equal, and so are the two list
response-rate ratios. Then $\rho_{cs}=\alpha_c\beta_s$, the product of a factor $\alpha_c$ that depends only
on census status and a factor $\beta_s$ that depends only on list status, with $\alpha_0/\alpha_1$ the common census
response-rate ratio and $\beta_0/\beta_1$ the common list response-rate ratio. For example, the rates $\rho_{11}=0.90$,
$\rho_{10}=0.75$, $\rho_{01}=0.72$ and $\rho_{00}=0.60$ satisfy (C$_0$): both census response-rate ratios are $0.80$ and
both list response-rate ratios are $5/6$, although response clearly depends on both census and list status.

(C$_0$) does not require the PES to be independent of the census. The census--PES dual-system estimator, which
ignores the list, converges to $N_{1+}+N_{0+}\bar\rho_0/\bar\rho_1$, where $N_{c+}$ is the number with census status $c$ and
$\bar\rho_c=(N_{c1}\rho_{c1}+N_{c0}\rho_{c0})/N_{c+}$ is their PES response rate averaged over list status; it is consistent only if $\bar\rho_0=\bar\rho_1$, and it undercounts when
the census-missed respond less (Supplementary Material, Section~S2). The PACeS estimator allows $\bar\rho_0$ and
$\bar\rho_1$ to differ freely; it needs only that the census response-rate ratio is the same for people on
and not on the list.

The PACeS estimator in effect estimates $N_{00}$ by $\hat R_{00}/\hat\rho^{\mathrm P}$, where
$\rho^{\mathrm P}=\rho_{10}\rho_{01}/\rho_{11}$ is the value of $\rho_{00}$ that (C$_0$) implies. If the people missed
by both respond less than this, the estimator is too low; if they respond more, it is too high. With the rates above,
$\rho^{\mathrm P}=0.60$; if the true $\rho_{00}$ were $0.50$, the estimator would be $17\%$ too low.

\begin{lemma}[weight invariance]\label{lem:weights}
(a) If every respondent weight in cell $(c,s)$ is multiplied by $a_cb_s$, then $\hat\zeta_R$ is unchanged.
(b) Suppose $\rho_i=\alpha_{c(i)}\beta_{s(i)}\gamma(v_i)$ for a variable $v$, and let $m_{cs}$ be the mean of
$\gamma(v_i)$ in cell $(c,s)$. Then $\psi=m_{11}m_{00}/(m_{10}m_{01})$, so (C$_0$) holds if the distribution of $v$
within the cells depends on $c$ only, or on $s$ only.
\end{lemma}

Part (a) covers any probability design and any weighting adjustment that depends only on census status or only on
list status, such as calibration to census counts. It generalises the observation of Zaslavsky and Wolfgang (1993,
Section~2.3) that sampling the third source in areas leaves the conditional odds ratio unchanged. Part (b) says when a
variable that drives response biases the PACeS estimator: only when its distribution depends on census and list
status jointly, which happens when $\zeta$ varies with $v$, or when $v$ affects both coverages. The no-bias conditions
are the collapsibility conditions of Whittemore (1978); compare van der Heijden, Cruyff, Smith, Bycroft, Graham and
Matheson-Dunning (2022). Section~5 shows how weighting can remove such bias.

%==================================================================================================================
\section{The TSE, the $\lambda$ Family and the Bracket}

\subsection{The family of response conditions}

For $\lambda\ge0$ and $\rho\in(0,1)$, let $g_\lambda(\rho)=\log\rho-\lambda\log(1-\rho)$, and consider the condition
\[
  g_\lambda(\rho_{11})+g_\lambda(\rho_{00})=g_\lambda(\rho_{10})+g_\lambda(\rho_{01}). \tag{C$_\lambda$}
\]
At $\lambda=0$ this is (C$_0$): the response probabilities multiply, $\rho_{cs}=\alpha_c\beta_s$. At $\lambda=1$ it is
$\operatorname{logit}\rho_{11}+\operatorname{logit}\rho_{00}=\operatorname{logit}\rho_{10}+\operatorname{logit}\rho_{01}$,
which we call (C$_1$): the response odds $o_{cs}=\rho_{cs}/(1-\rho_{cs})$ multiply, $o_{11}o_{00}=o_{10}o_{01}$. As $\lambda\to\infty$, (C$_\lambda$) divided by $\lambda$ tends to
$(1-\rho_{11})(1-\rho_{00})=(1-\rho_{10})(1-\rho_{01})$: the non-response probabilities multiply. (C$_1$)
is the absence of a three-factor interaction in the census $\times$ list $\times$ response table (Bartlett 1935;
Bishop, Fienberg and Holland 1975), because the census $\times$ list odds ratio among respondents divided by that
among non-respondents is $o_{11}o_{00}/(o_{10}o_{01})$. (C$_0$) asks the two census response-rate ratios to be
equal; (C$_1$) asks the same of the ratios of response odds, $o_{01}/o_{11}=o_{00}/o_{10}$. Which holds depends
on the scale: the rates of Section~3 satisfy (C$_0$) but not (C$_1$), since their odds are $9.0$, $3.0$, $2.57$ and
$1.5$, and $9.0\times1.5\ne3.0\times2.57$.

\begin{definition}[TSE]\label{def:tse}
Form the census $\times$ list $\times$ PES table. The PES respondents $\hat R_{cs}$ are observed in all four cells,
and the weighted numbers not counted by the PES, $\hat Q_{cs}=N_{cs}-\hat R_{cs}$, in the three listed cells. The TSE
fits the log-linear model without the three-factor interaction, which with one unobserved cell sets
$\hat Q_{00}\hat Q_{11}/(\hat Q_{10}\hat Q_{01})=\hat\zeta_R$, and estimates $N_{00}$ by
$\widehat N_{00}^{\mathrm{TSE}}=\hat R_{00}+\hat Q_{00}$. This is the design-weighted TSE.
\end{definition}

Define
\[
  \rho^{\mathrm P}=\frac{\rho_{10}\rho_{01}}{\rho_{11}},\qquad
  1-\rho^{\infty}=\frac{(1-\rho_{10})(1-\rho_{01})}{1-\rho_{11}}. \tag{3}
\]
Then (C$_\lambda$) can be written as
\[
  \log\frac{\rho_{00}}{\rho^{\mathrm P}}=\lambda\log\frac{1-\rho_{00}}{1-\rho^{\infty}} . \tag{4}
\]
For each $\lambda\ge0$, (4), read as an equation in $\rho_{00}$ with $\rho^{\mathrm P}$ and $\rho^\infty$ fixed, has one root $\rho_{00}(\lambda)$ in $(0,1)$, the response rate that (C$_\lambda$)
extrapolates to cell $00$. At $\lambda=0$ it is $\rho^{\mathrm P}$. At $\lambda=1$ it is
$\rho^{\mathrm T}=\rho^{\mathrm P}/(1-\rho^\infty+\rho^{\mathrm P})$. As $\lambda\to\infty$ it tends to
$\max(\rho^\infty,0)$, the value at which non-response probabilities multiply. With the rates of Section~3,
$\rho^{\mathrm P}=0.600$, $\rho^\infty=0.30$ and $\rho^{\mathrm T}=0.462$.

Define the family of estimators
\[
  \widehat N_{00}(\lambda)=\frac{\hat R_{00}}{\hat\rho_{00}(\lambda)},\qquad\text{with target}\qquad
  N_{00}(\lambda)=\frac{R_{00}}{\rho_{00}(\lambda)}=N_{00}\,\frac{\rho_{00}}{\rho_{00}(\lambda)},
\]
where $\rho_{00}(\lambda)$ is the root of (4), and $\hat\rho_{00}(\lambda)$ is the root of (4) with $\rho^{\mathrm P}$
and $\rho^\infty$ replaced by $\hat\rho^{\mathrm P}$ and $\hat\rho^\infty$, obtained from (3) with
$\hat\rho_{cs}=\hat R_{cs}/N_{cs}$ in place of $\rho_{cs}$.
The listed rates $\hat\rho_{11}$, $\hat\rho_{10}$ and
$\hat\rho_{01}$ are consistent, and the root of (4) depends continuously on them, so $\hat\rho_{00}(\lambda)$
converges to $\rho_{00}(\lambda)$. Hence $\widehat N_{00}(\lambda)$
converges to $N_{00}(\lambda)$ under any response mechanism (Supplementary Material, Section~S2), and is consistent for $N_{00}$ if and only if
$\rho_{00}(\lambda)=\rho_{00}$, that is, if and only if (C$_\lambda$) holds. Because $\rho_{00}(\lambda)$ varies
with $\lambda$, this can happen for at most one $\lambda$ in the usual case defined below.

\begin{proposition}[family members]\label{prop:members}
(i) $\widehat N_{00}(0)=\widehat N_{00}^{\mathrm P}$. (ii) $\widehat N_{00}(1)=\widehat N_{00}^{\mathrm{TSE}}$.
(iii) For every $\lambda\ge0$, $\widehat N_{00}(\lambda)=\hat\tau(\lambda)\,\widehat N_{00}^{\mathrm P}$, where
$\hat\tau(\lambda)=\hat\rho_{00}(0)/\hat\rho_{00}(\lambda)$ is the transfer factor; at $\lambda=1$,
\[
  \hat\tau(1)=1+\hat\rho^{\mathrm P}-\hat\rho^{\infty} .
\]
(iv) The target of $\hat\tau(\lambda)$ is $1/\psi(\lambda)$, where $\psi(\lambda)=\rho_{00}(\lambda)/\rho^{\mathrm P}$
is the interaction ratio (2) that member $\lambda$ implies.
\end{proposition}

\begin{corollary}[one chain]\label{cor:chain}
$\widehat N_{00}^{\mathrm{TSE}}=\hat\tau(1)\,\hat\zeta_R\,D$. The factor $\hat\zeta_R$ corrects the list
dual-system estimate $D$ for census--list dependence under (C$_0$); the factor $\hat\tau(1)$ changes the response
model from (C$_0$) to (C$_1$).
\end{corollary}

Moving from $D$ to the PACeS estimator adds information, the PES. Moving from the PACeS estimator to the TSE adds
none: both use the same $\hat\rho_{cs}$.

\subsection{The bracket}\label{sec:bracket}

\begin{lemma}[monotonicity]\label{lem:mono}
Assume $\rho^{\mathrm P}<1$. If $\rho^{\mathrm P}>\rho^\infty$, then $\rho_{00}(\lambda)$ is strictly decreasing in
$\lambda$; if $\rho^{\mathrm P}<\rho^\infty$, it is strictly increasing; if they are equal, it is constant. Moreover
$\rho^{\mathrm P}>\rho^\infty$ if and only if $(\rho_{11}-\rho_{10})(\rho_{11}-\rho_{01})>0$.
\end{lemma}

The usual case is that people on both lists respond best, $\rho_{11}>\max(\rho_{10},\rho_{01})$. Then
$\rho^\infty<\rho^{\mathrm T}<\rho^{\mathrm P}$, and the direction can be checked from the data, since the listed
rates are estimable.

\begin{theorem}[the bracket]\label{thm:bracket}
Assume $\rho^{\mathrm P}<1$. If the true $\rho_{00}$ lies between $\rho_{00}(0)$ and $\rho_{00}(1)$, which holds if and only if
(C$_{\lambda^*}$) holds for some $\lambda^*\in[0,1]$, then
\[
  \min\{N_{00}(0),N_{00}(1)\}\le N_{00}\le\max\{N_{00}(0),N_{00}(1)\} .
\]
In the usual case the PACeS estimator is the lower end and the TSE the upper end.
\end{theorem}

Theorem~\ref{thm:bracket} is conditional. A user who accepts either of the two
estimators in current use, or anything between them, must therefore accept the bracket. The data cannot check the
condition: in cell $00$ they give only $\hat R_{00}$, whose expectation $N_{00}\rho_{00}$ is the same for fewer people
who respond more as for more people who respond less, and every member of the family fits the observed data exactly.
So $\lambda$ is not identified, and choosing it needs information from outside the three sources, such as an intensive
follow-up of PES non-respondents in cell $00$ or demographic benchmarks (Bell 1993). What the data do determine is the
width of the bracket: by Proposition~\ref{prop:members}, the TSE exceeds the PACeS estimator by the relative amount
$\hat\tau(1)-1=\hat\rho^{\mathrm P}-\hat\rho^\infty$, which is $0.30$ with the rates of Section~3.

In the usual case the bracket also bounds the bias of the PACeS estimator: $N_{00}(0)=\psi N_{00}$ and
$N_{00}(1)=N_{00}(0)/\psi(1)$, so $\psi(1)-1\le\psi-1\le0$. The PACeS estimator can only underestimate, by a relative
amount of at most $1-\psi(1)=(\rho^{\mathrm P}-\rho^\infty)/(1+\rho^{\mathrm P}-\rho^\infty)$, $23\%$ in the example.

The bracket fails exactly when no member of the family between $\lambda=0$ and $\lambda=1$ is the true
one, and it can fail in two directions. If $\rho_{00}<\rho_{00}(1)$, the TSE also underestimates. This is the downward
bias that heterogeneous catchability causes in capture--recapture (Kadane, Meyer and Tukey 1999, Corollary~2; Darroch et al.\ 1993,
Section~6.3): the people hardest to count are often also the hardest to list and to interview. If
$\rho_{00}>\rho^{\mathrm P}$, the PACeS estimator overestimates, for example when $\rho_{00}$ is close to the average
of $\rho_{10}$ and $\rho_{01}$. Zaslavsky and Wolfgang (1993) take a mechanism of the second kind as a lower bound.
Their estimator $\widehat N_{00}^{\mathrm W}=\hat R_{00}(N_{10}+N_{01})/(\hat R_{10}+\hat R_{01})$ assumes that the
people missed by both respond like those on exactly one list, $\rho_{00}=\rho^{\mathrm W}$, the average response
rate of cells $10$ and $01$. Zaslavsky and Wolfgang argued for this bound with administrative lists in the role of our PES: people missed by both the census and the PES cannot be captured by the lists at a higher rate than those missed by one. With an interview-based PES it becomes an assumption about interview response, which holds when the people missed by both lists are also among the hardest to interview. In the usual case $\rho^{\mathrm P}<\min(\rho_{10},\rho_{01})\le\rho^{\mathrm W}$, so
the outer bracket $[N_{00}^{\mathrm W},N_{00}(1)]$, with $N_{00}^{\mathrm W}=N_{00}\rho_{00}/\rho^{\mathrm W}$, holds
under the weaker lower-end condition $\rho_{00}\le\rho^{\mathrm W}$, at the price of width: in the example it is
$[0.82\,N_{00}(0),\,1.30\,N_{00}(0)]$ when $N_{10}=N_{01}$. Raising the upper end to a member $\lambda>1$ is not a
remedy: as $\lambda\to\infty$ the upper end grows to $N_{00}(0)\rho^{\mathrm P}/\rho^\infty$, twice the PACeS
estimate in the example, and is unbounded when $\rho^\infty\le0$. We report the member $\lambda=2$ only as a
sensitivity check; in the example $N_{00}(2)=1.44\,N_{00}(0)$.

\subsection{An interval for the bracket}

\begin{corollary}[hull interval]\label{cor:hull}
Let $[L_{\mathrm P},U_{\mathrm P}]$ and $[L_{\mathrm T},U_{\mathrm T}]$ be equal-tailed confidence intervals for $N_{00}(0)$ and
$N_{00}(1)$, each with asymptotic tail probabilities $\alpha/2$, and let
$H=[\min(L_{\mathrm P},L_{\mathrm T}),\ \max(U_{\mathrm P},U_{\mathrm T})]$. Under the condition of
Theorem~\ref{thm:bracket}, $\liminf\Pr(N_{00}\in H)\ge1-\alpha$, and if $N_{00}$ lies strictly between $N_{00}(0)$ and
$N_{00}(1)$, then $\Pr(N_{00}\in H)\to1$.
\end{corollary}

For example, $L_{\mathrm P}$ and $U_{\mathrm P}$ can be the limits of a Wald interval for the PACeS estimate on the
log scale, and $L_{\mathrm T}$ and $U_{\mathrm T}$ those for the TSE; percentile bootstrap intervals also have the
one-sided tail probabilities the corollary needs. $H$ is the interval of Horowitz and Manski (2000), as used by Dulce Rubio and Kennedy (2024, eq.~36).
It is conservative when the bracket is wide relative to the standard errors. Imbens and Manski (2004) and Stoye (2009)
give shorter intervals with coverage $1-\alpha$ at every point of the bracket, but these need an estimate of the
width and a further condition when the width may be near zero. We keep $H$: with Wald intervals it is longer than the
Imbens--Manski interval by at most $0.31$ standard errors at each end, at the 95\% level.

%==================================================================================================================
\section{Non-response That Depends on a PES Variable}

Let $z$ be a categorical variable recorded by the PES, such as labour-force status, with groups $z=1,\dots,Z$, and
suppose the census counts by $z$, $N_{1+}(z)=N_{11}(z)+N_{10}(z)$, are known. The PREG estimator of Chipperfield et
al.\ (2017, eq.~(13)) is a regression estimator with these benchmarks. When the census and the PES classify $z$ alike,
it reduces to multiplying every respondent's weight in group $z$ by
\[
  \hat g(z)=\frac{N_{1+}(z)}{\hat R_{1+}(z)},\qquad \hat R_{1+}(z)=\hat R_{11}(z)+\hat R_{10}(z),
\]
whether or not the census counted that respondent (Supplementary Material, Section~S3). We apply these weights to the
respondent totals and form only the PACeS estimator from them, $\widehat N^g_{00}=\hat\zeta^g_RD$.
The weights make the respondents in each group $z$ stand for everyone the census counted in $z$, non-respondents
included, so the TSE, which models the non-respondents, has none left to model among the census-counted.

\begin{assumption}[response model]\label{ass:resp}
Within cell $(c,s)$ and group $z$, $\rho_i=\alpha_c\beta_s\gamma_c(z)$.
\end{assumption}

Assumption~\ref{ass:resp} lets response depend on census status, list status and $z$. In group $z$ the census
response-rate ratio is $\alpha_0\gamma_0(z)/\{\alpha_1\gamma_1(z)\}$, which may vary with $z$, while the list
response-rate ratio is $\beta_0/\beta_1$, the same in every group. Chipperfield et al.'s condition that PES response is independent of census
capture within $z$ (their eq.~(10)) requires that, within each $z$, the census-missed respond at the same
average rate as the census-counted.

\begin{theorem}[PREG weights]\label{thm:preg}
Under Assumption~\ref{ass:resp} and the conditions of Section~2 within each group $z$, let
$\bar\beta(z)=\{\beta_1N_{11}(z)+\beta_0N_{10}(z)\}/N_{1+}(z)$. Then $\hat g(z)$ converges to
$g(z)=1/\{\alpha_1\gamma_1(z)\bar\beta(z)\}$, and:
(a) without PREG, the target of $\hat\zeta_R$ is $\zeta B_{11}B_{00}/(B_{10}B_{01})$, where
$B_{cs}=N_{cs}^{-1}\sum_z\gamma_c(z)N_{cs}(z)$, so the PACeS estimator is biased whenever the mean of $\gamma_c$
differs across the cells;
(b) if $\gamma_0(z)/\gamma_1(z)$ and $\bar\beta(z)$ do not depend on $z$, then $\widehat N^g_{00}$ is consistent for
$N_{00}$;
(c) if $\gamma_0(z)/\gamma_1(z)$ varies with $z$, PREG does not remove the bias in general.
\end{theorem}

The condition in (b) is much weaker than that of Chipperfield et al. It does not require census coverage to be the
same in every group, or the census-missed to respond as well as the census-counted. It requires only that the census response-rate ratio, $\alpha_0\gamma_0(z)/\{\alpha_1\gamma_1(z)\}$, is
the same in every group, that is, that $z$ changes
the response probability by the same factor whatever the census status. With $z$ equal to age, if young census-counted people respond at $80\%$ of the rate of
older census-counted people, young census-missed people must respond at $80\%$ of the rate of older census-missed
people. This is plausible when age acts on response through circumstances shared by everyone of that age, and fails
when the census-missed are different kinds of people in different age groups. When the census and the PES classify
$z$ alike, the estimator of Chipperfield et al.\ for group $z$ is the census--PES dual-system estimator of Section~3
within $z$ (Supplementary Material, Section~S3), which converges to $N_{1+}(z)+N_{0+}(z)\bar\rho_0(z)/\bar\rho_1(z)$, where
$N_{0+}(z)=N_{01}(z)+N_{00}(z)$ and $\bar\rho_c(z)$ is $\bar\rho_c$ of Section~3 computed within group $z$. Its bias, $N_{0+}(z)\{\bar\rho_0(z)/\bar\rho_1(z)-1\}$, is zero only if $\bar\rho_0(z)=\bar\rho_1(z)$.
If the census-missed respond at two-thirds the rate of the census-counted in every group, it finds only two-thirds
of the census-missed, while the PACeS estimator with PREG weights is unbiased.

\paragraph{Post-stratification when the list also records $z$.} If the list also records $z$, classified as by the
census and the PES, both estimators can instead be computed within each group $z$ and summed.

\begin{corollary}[post-stratification]\label{cor:post}
Suppose the census, the list and the PES record $z$ alike. Under the conditions of Section~2 within each group $z$,
the sum over the groups of the PACeS estimators computed within each group is consistent for $N_{00}$ if (C$_0$)
holds within each group, and the sum of the within-group TSEs is consistent for $N_{00}$ if (C$_1$) holds within
each group. No condition on $\gamma_0/\gamma_1$ or $\bar\beta(z)$ is needed.
\end{corollary}

This follows by applying Section~4.1 and Proposition~\ref{prop:members} within each group, with $\lambda=0$ and
$\lambda=1$. When it is possible, post-stratification is the better method, for three reasons. It needs only the
condition of each estimator within each group, with no condition across groups. It adjusts the TSE as well as the PACeS estimator,
because each group keeps its own non-respondents. And it keeps the bracket: Theorem~\ref{thm:bracket} applies within
each group, with its own $\lambda$, so $N_{00}$ lies between the sum over the groups of the smaller of the two targets
and the sum of the larger. In the usual case the PACeS estimator is the lower end in every group, and these are the
two national sums. Otherwise the national sums can miss $N_{00}$, and the group minima and maxima must be summed.
Corollary~\ref{cor:hull} then applies with these two sums in place of $N_{00}(0)$ and $N_{00}(1)$. Confidence limits
for the sums cannot be obtained by the delta method, because a minimum or maximum of two estimates is not a smooth
function of the data; they can be obtained by the bootstrap. The method has two costs: each group needs
enough respondents in cell $00$, and it cannot be used when the list does not record $z$, because $D(z)$ is then
unknown. The PREG weights need $z$ only from the census and the PES, and allow the census to record it differently;
the price is the condition in (b).

\paragraph{When the census records $z$ differently.} The census may record a respondent in a class $x$ that differs
from the PES group $z$. Let $\hat M(x,z)$ be the weighted number of respondents whom the census counted in class $x$
and the PES recorded in group $z$, and $N_C(x)$ the census count of class $x$. Then the PREG factors solve
\[
  \sum_z\hat g(z)\,\hat M(x,z)=N_C(x)\qquad\text{for every }x , \tag{5}
\]
the instrumental calibration of Kott and Chang (2010), with the PES group as the instrument. Let
$\hat P_{zx}=\hat M(x,z)/\hat R_{1+}(z)$, the share of the census-counted respondents in group $z$ whom the census
records in class $x$. Then (5) is $\hat P^{\top}\hat{\mathbf N}_{1+}=\mathbf N_C$, where $\hat{\mathbf N}_{1+}$ has entries
$\hat g(z)\hat R_{1+}(z)$ and $\mathbf N_C$ has entries $N_C(x)$: the factors estimate the misclassification matrix from the matched
respondents and invert it, the matrix method of correcting for misclassification (Kuha and Skinner 1997). If the
respondents whom the census counted are misclassified at the same rates as all the census-counted, and the
misclassification matrix is invertible, the solution of (5) has the same limit $g(z)$, and Theorem~\ref{thm:preg}(b)
and (c) carry over (Supplementary Material, Section~S3). We call PACeS with these factors instrumental PREG. The naive alternative, naive PREG, uses
$N_C(z)/\hat R_{1+}(z)$ as if the census class were the PES group, and does not have this limit.

Table~\ref{tab:preg} gives expected values (no sampling error) on the simulation population of Section~6, with
$\zeta$ multiplied by $1$, $2$ and $1.5$ for the employed, the unemployed and those not in the labour force. In Design~A
the response factor of $z$ is the same in all four cells, so (b) holds apart from a second-order term from
$\bar\beta(z)$; in Design~B it applies only to the census-missed, the case of (c). PREG removes a bias of $-4.5\%$ in
Design~A, the naive factors leave $+0.7\%$ to $+1.4\%$ when the census misclassifies $z$, and the instrumental factors
leave none. In Design~B PREG has no effect, and the bracket is the fallback.

\begin{table}[ht]
\centering
\caption{Relative bias (\%) of the PACeS estimator of $N_{00}$ without PREG weights and with naive or
instrumental PREG weights (Section~5), national, expected values. $P_1$: the census agrees with
the PES on labour-force status for $92.8\%$ of the census-counted; $P_2$: $40\%$ agreement for the unemployed.
Matrices in the Supplementary Material, Section~S3.}\label{tab:preg}
\begin{tabular}{lllll}
\hline
Design & Census coding of $z$ & No PREG & Naive PREG & Instrumental PREG\\
\hline
A & As the PES & $-4.5$ & $0.0$ & $0.0$\\
A & $P_1$ & $-4.5$ & $+0.7$ & $0.0$\\
A & $P_2$ & $-4.5$ & $+1.4$ & $0.0$\\
B & As the PES & $-7.0$ & $-7.0$ & $-7.0$\\
\hline
\end{tabular}
\end{table}

%==================================================================================================================
\section{Simulations}

Two simulations test the results of Sections 3 and 4. The first asks when the bracket fails; it uses populations
without sampling, so that each end can be compared with $N_{00}$ exactly. The second asks whether, when the bracket
holds, the estimators and the hull interval work with a PES sample, nationally and by state.

\subsection{When each end fails: populations with correlated heterogeneity}

\paragraph{Finding.} When the people hardest to count are also the hardest to list and to interview, either end of
the bracket can fail. Which end fails depends on the size of the hardest group; the Zaslavsky--Wolfgang lower end never
failed.

\paragraph{Set-up.} No PREG weights are used: the classes are not observed. Each population is a mixture of $K=2$,
$3$ or $5$ latent classes. Everyone in a class has the same probability of being counted by the census, of being on
the list and of responding to the PES if selected, and census and list capture are independent within a class. Across
classes the three probabilities are drawn at random and then ordered together, so that the classes hardest to count
are also the hardest to list and to interview, the strongest form of correlated heterogeneity. The proportions of the
population in the classes are drawn at random from a Dirichlet$(1,\dots,1)$ distribution. Within a class, PES response
(M1) depends on the class only; (M2) is also multiplied by factors for census and list status, so that (C$_0$) holds
within each class; or (M3) has its log odds reduced for census and list status, so that (C$_1$) holds within each
class. We kept only populations whose observable rates resemble a national census: census coverage $0.93$--$0.99$,
list coverage $0.85$--$0.98$, $\rho_{11}$ in $0.85$--$0.97$, $\rho_{10}$ and $\rho_{01}$ in $0.55$--$0.90$, and
$\rho_{11}>\max(\rho_{10},\rho_{01})$. In them cell $00$ is $0.6$--$1.5\%$ of the population. Details are in the
Supplementary Material, Section~S4.

\paragraph{Results.} The PACeS end was too high in $17$--$27\%$ of populations under (M1) and (M2) and in $2\%$
under (M3); the TSE end was too low in $30$--$56\%$ under (M1) and $47$--$64\%$ under (M3) (Table~\ref{tab:sim}). The
reason is the size of the hardest class. When it is small, it adds little to the three listed cells but much to cell
$00$, whose response rate then falls below what every member of the family extrapolates, and the TSE end is too low.
When it is large, it lowers the response rates of cells $10$ and $01$, the family over-extrapolates the fall, and the
PACeS end is too high. The calibration keeps mostly small hardest classes, with a median share of $2$--$8\%$, which is
why, except under (M2), the TSE end fails more often. The Zaslavsky--Wolfgang end never overestimated $N_{00}$ but was loose. Errors by
size of the hardest class, and for members $\lambda>1$, are in the Supplementary Material, Section~S4.

\begin{table}[ht]
\centering
\caption{Populations with correlated heterogeneity: percentage of populations in which each end fails and in which
each bracket holds. $n$: populations kept. ``Hardest share'': median proportion of the population in the hardest class.
Z\&W: the lower end of Zaslavsky and Wolfgang (1993).}\label{tab:sim}
\begin{tabular}{llrrrrrrr}
\hline
 & & & Hardest & Z\&W end & PACeS end & TSE end & Bracket & Outer bracket\\
 & $K$ & $n$ & share & too high & too high & too low & held & held\\
\hline
(M1) & 2 & 4000 & 8\% & 0 & 22 & 56 & 22 & 44\\
     & 3 & 3550 & 4\% & 0 & 23 & 45 & 32 & 55\\
     & 5 & 1026 & 2\% & 0 & 27 & 30 & 43 & 70\\
(M2) & 2 & 4000 & 7\% & 0 & 17 & 6 & 77 & 94\\
     & 3 & 3340 & 4\% & 0 & 18 & 6 & 76 & 94\\
     & 5 & 736 & 2\% & 0 & 19 & 5 & 76 & 95\\
(M3) & 2 & 4000 & 7\% & 0 & 2 & 64 & 35 & 36\\
     & 3 & 3236 & 4\% & 0 & 2 & 58 & 40 & 42\\
     & 5 & 686 & 2\% & 0 & 2 & 47 & 51 & 53\\
\hline
\end{tabular}
\par\smallskip{\raggedright\footnotesize Bracket: from the PACeS end, $N_{00}(0)$, to the TSE end, $N_{00}(1)$. Outer bracket:
from the Z\&W end to the TSE end. In every population the PACeS end is at or below the TSE end, so the columns
``PACeS end too high'', ``TSE end too low'' and ``Bracket held'' add to $100$ (up to rounding); and because the
Z\&W end never failed, ``Outer bracket held'' $=100-{}$``TSE end too low''.\par}
\end{table}

\subsection{A realistic population: sampling error, states and the hull interval}

\paragraph{Finding.} When response follows a member of the family between the two estimators, they lie on either side
of $N_{00}$ and the hull interval covers it, nationally and in every state. Each domain needs its own odds ratio, and
in small states the bracket is very wide.

\paragraph{Set-up.} The population, derived from the ABS census reference file (see the Data Availability Statement),
has $840{,}402$ persons aged 15--37 in eight states and territories and 55 areas, 11 of which we made hard to count.
Each person's probability of being counted by the census follows a logistic model, lower in hard-to-count areas, for
ages 15--25, by labour-force status and by a random area effect; the list follows a similar model. National coverage is
$96.6\%$ for the census and $88.0\%$ for the list. Within each type of person (area, age group and labour-force status)
the census $\times$ list odds ratio is set to $\zeta$: $1.2$ or $3$ for everyone, doubled in hard-to-count areas and
again for the young, or varying smoothly across areas. In each replicate everyone's census and list status is drawn
afresh, and a simple random sample of $45{,}000$ persons is drawn as the PES. Response depends on the cell: moderate,
$(\rho_{11},\rho_{10},\rho_{01})=(0.92,0.85,0.85)$, or strong, $(0.92,0.75,0.80)$, with $\rho_{00}$ set by a member of
the family ($\lambda=0$, $\tfrac12$, $1$ or $2$) or, outside it, the average of $\rho_{10}$ and $\rho_{01}$. The PACeS
estimator and the TSE are computed directly for the nation and for each state, each with its own respondent odds ratio
and the design weights only, with 90\% Wald intervals on the log scale. There are 1,000 replicates.

\paragraph{Results.} Nationally, each estimator was unbiased under its own condition, and for $\lambda\in[0,1]$ the two
were $7\%$ apart under moderate response and $28\%$ under strong response. The hull interval covered $N_{00}$ in
$93$--$100\%$ of replicates for $\lambda\in[0,1]$, falling to $72$--$93\%$ at $\lambda=2$ and $22$--$70\%$ outside the
family. Coverage near $95\%$ is expected: when $N_{00}$ is at one end of a bracket that is wide
relative to sampling error, the $90\%$ hull interval can miss it only in one tail (Corollary~\ref{cor:hull}). The list dual-system estimate was $17$--$66\%$ too low. The states behave as the nation does
(Table~\ref{tab:states}): the hull interval covered $N_{00}$ in $94$--$98\%$ of replicates, with half-widths of
$39$--$63\%$ in the four largest states and $140$--$355\%$ in the four smallest, which hold $1$--$7\%$ of the
population. Applying the national respondent odds ratio to a state's $D$ instead of the state's own gave biases of
$-8\%$ to $+102\%$ although (C$_0$) held (Section~8). Further results are in the Supplementary Material, Section~S5.

\begin{table}[ht]
\centering
\caption{Design-based simulation, $\zeta$ varying with area difficulty and age, strong response, 1,000 replicates:
relative bias / RMSE (\%) of the PACeS estimator and the TSE, and coverage / half-width (\%) of the 90\% hull
interval, by state. cov.: coverage; HW: half-width, $e^{m/2}-1$, where $m$ is the mean over replicates of $\log(U/L)$ for the interval $[L,U]$.}\label{tab:states}
\begin{tabular}{lcccccc}
\hline
 & \multicolumn{3}{c}{PACeS true ($\lambda=0$)} & \multicolumn{3}{c}{TSE true ($\lambda=1$)}\\
Domain & PACeS & TSE & Hull & PACeS & TSE & Hull\\
 & bias/RMSE & bias/RMSE & cov./HW & bias/RMSE & bias/RMSE & cov./HW\\
\hline
National & $0.4/6.8$ & $28.1/29.4$ & 95/27 & $-21.8/22.6$ & $-0.2/7.6$ & 95/28\\
NSW & $0.5/12.4$ & $28.4/32.7$ & 95/39 & $-21.7/24.0$ & $-0.3/13.9$ & 95/42\\
Vic. & $1.7/14.8$ & $29.1/34.5$ & 94/45 & $-21.4/25.0$ & $0.2/17.1$ & 95/49\\
Qld & $0.5/13.3$ & $28.1/33.3$ & 95/42 & $-21.1/23.8$ & $0.9/15.2$ & 95/45\\
SA & $1.7/46.2$ & $28.6/65.3$ & 95/154 & $-19.9/45.9$ & $0.5/52.9$ & 98/179\\
WA & $1.4/19.6$ & $28.7/38.5$ & 95/58 & $-21.2/26.9$ & $0.1/22.0$ & 94/63\\
Tas. & $5.7/67.0$ & $30.7/88.8$ & 95/240 & $-17.7/59.6$ & $1.9/71.0$ & 98/274\\
NT & $9.3/48.8$ & $36.6/76.7$ & 96/142 & $-17.7/42.3$ & $5.3/57.7$ & 95/159\\
ACT & $7.1/83.3$ & $35.6/116.2$ & 95/314 & $-13.7/74.8$ & $7.5/95.7$ & 97/354\\
\hline
\end{tabular}
\end{table}

%==================================================================================================================
\section{Application: a Synthetic Indigenous Population by State}

\paragraph{Finding.} With three sources that record Indigenous status differently, a stratified PES and lower response
among Indigenous people, the PACeS estimator and the TSE recovered the Indigenous population within $2\%$ in the nation
and the five larger states. The bracket is narrow because few Indigenous people are missed by both lists, and a PES of
this size cannot support direct estimates in the three smallest jurisdictions.

\paragraph{Set-up.} Census undercount of Indigenous Australians is large and varies by state. On the population of
Section~6.2 we simulated Indigenous status, calibrated to published 2021 figures: $3.8\%$ of the population, $29\%$ in
the Northern Territory and more in remote areas. Census and list capture are lower for Indigenous people and in remote
areas: census coverage $0.883$ for Indigenous and $0.968$ for other people, list coverage $0.773$ and $0.880$. The
census records Indigenous status with sensitivity $0.91$, the list with sensitivity varying by state from $0.60$ to
$0.95$, and the PES records true status. The PES of $45{,}000$ persons is stratified, with four times the sampling
fraction in the Northern Territory and twice in areas with many Indigenous people, and Indigenous people respond less
($\rho_{11}=0.82$ against $0.92$). Estimation (i) applies instrumental PREG weights by Indigenous status and
remoteness; (ii) reclassifies the census and list counts to true status using models fitted to the matched
respondents; and (iii) computes the PACeS estimator and the TSE directly for each state, each with its own respondent
odds ratio and transfer factor. Hull intervals come from a bootstrap that also redraws the reclassified and predicted
counts. There are 1,000 replicates; intervals are computed on the first 200, each with 99 bootstrap resamples.

\paragraph{Results.} The census missed $12\%$ of Indigenous people nationally and $26\%$ in the Northern Territory,
and the list dual-system estimate was still $4$--$8\%$ too low (Table~\ref{tab:indig}). The PACeS estimator and the TSE
had biases within $\pm1.6\%$, whichever response condition held, and the hull interval covered the Indigenous
population in $86$--$94\%$ of replicates at half-widths of $3$--$11\%$. Coverage is nearer $90\%$ than in Section~6.2 because the bracket is narrow
relative to sampling error, so the hull is close to a single $90\%$ interval. The two estimates of $N_{00}$ differ by up to
$13\%$, but because cell $00$ is only about $5\%$ of the Indigenous population, the estimated totals differ by only
$0.3$--$1.6\%$. In South Australia, Tasmania and the Australian Capital Territory, the PES is expected to include fewer
than two Indigenous persons missed by both lists, so we report only the census and the list dual-system estimate;
estimates there would need a larger sample or pooling across states (Section~8).

\begin{table}[ht]
\centering
\small
\caption{Synthetic Indigenous population, 1,000 replicates: relative bias / RMSE (\%) of the estimated Indigenous
population, and coverage / half-width (\%) of the 90\% hull interval (first 200 replicates), by state. cov.: coverage; HW: mean half-width, $(U-L)/2$ as a percentage of the true
Indigenous population. The census
and the list dual-system estimate (DSE) do not depend on response; their values are for (C$_0$). n.a.: no direct estimate
(see text).}\label{tab:indig}
\setlength{\tabcolsep}{4pt}
\begin{tabular}{lcccccccc}
\hline
 & & & \multicolumn{3}{c}{PACeS true ($\lambda=0$)} & \multicolumn{3}{c}{TSE true ($\lambda=1$)}\\
Domain & Census & List DSE & PACeS & TSE & Hull & PACeS & TSE & Hull\\
 & bias/RMSE & bias/RMSE & bias/RMSE & bias/RMSE & cov./HW & bias/RMSE & bias/RMSE & cov./HW\\
\hline
National & $-12.3/12.3$ & $-3.7/3.9$ & $-0.1/1.4$ & $0.4/1.5$ & 88/3 & $-0.9/1.6$ & $-0.3/1.4$ & 90/3\\
NSW & $-10.2/10.3$ & $-3.2/3.5$ & $0.1/2.0$ & $0.5/2.2$ & 89/4 & $-0.6/2.1$ & $-0.1/2.2$ & 92/4\\
Vic. & $-8.4/8.5$ & $-2.6/3.1$ & $-0.3/2.2$ & $0.0/2.3$ & 86/4 & $-0.9/2.3$ & $-0.6/2.3$ & 94/4\\
Qld & $-15.2/15.3$ & $-4.4/4.6$ & $0.3/2.4$ & $1.0/2.8$ & 90/5 & $-0.3/2.4$ & $0.4/2.7$ & 90/5\\
SA & $-0.9/1.9$ & $-0.4/3.1$ & n.a. & n.a. & n.a. & n.a. & n.a. & n.a.\\
WA & $-16.3/16.3$ & $-4.3/4.5$ & $0.6/3.0$ & $1.2/3.5$ & 91/6 & $-0.2/2.8$ & $0.5/3.2$ & 94/6\\
Tas. & $-1.5/2.9$ & $-0.9/3.3$ & n.a. & n.a. & n.a. & n.a. & n.a. & n.a.\\
NT & $-26.3/26.3$ & $-7.6/7.8$ & $1.2/4.6$ & $1.6/5.0$ & 86/8 & $-0.2/5.0$ & $1.4/6.4$ & 91/11\\
ACT & $-6.1/6.4$ & $-1.1/2.5$ & n.a. & n.a. & n.a. & n.a. & n.a. & n.a.\\
\hline
\end{tabular}
\end{table}

%==================================================================================================================
\section{Concluding Remarks}

Treating the PES as a sample rather than a list explains why the PACeS estimator and the TSE differ, and when the
truth lies between them. Every estimator of $N_{00}$ from these three sources fixes $\rho_{00}$, the response rate of the people missed by both lists, which the data cannot estimate: the PACeS estimator sets it to $\rho^{\mathrm P}$, the TSE to $\rho_{00}(1)$, and the lower end of Zaslavsky and Wolfgang to $\rho^{\mathrm W}$. The choice is the statistician's, and should be stated. Those who accept the PACeS or the TSE assumption, or any member of the family between them, should report the bracket, with the hull interval of Corollary~\ref{cor:hull}. Those who believe that the people missed by both lists respond to the PES no better than those on one list should report the outer bracket, which is wider but cannot overestimate at its lower end. Zaslavsky and Wolfgang argued for this belief with administrative lists; with an interview-based PES it must be judged on its own. The bracket is conditional: when the people hardest to
count are also the hardest to list and to interview, the TSE end can be too low, and when that group is large, the
PACeS end can be too high. Only information from outside the three sources can check this.

\paragraph{States and smaller areas.} The PACeS estimator and the bracket apply directly to any domain that both lists
record, such as a state or territory, the level down to which the Australian Bureau of Statistics publishes its
estimates. Each domain needs its own respondent odds ratio: the national odds ratio applied to a state's list
dual-system estimate is biased when coverage differs between states, because the odds ratio of a sum of tables is not
an average of their odds ratios (Whittemore 1978). Kadane, Meyer and Tukey (1999, Theorem~1) give the odds ratio of the sum exactly: a weighted average of the state odds ratios multiplied by $1+\mathrm{cov}(C,K)/\{\mathrm E(C)\,\mathrm E(K)\}$, where $K$ is a state's odds of being on the list among the people the census counts and $C$ its odds of being counted by the census among the people on the list. So even states that share one odds ratio give a different national odds ratio when the two coverages vary together across states, which is Yule's association paradox. In capture--recapture this is the ``reverse correlation bias'' of
Bell (1993). In the simulation of Section~6.2 it gave state biases of $-8\%$ to $+102\%$ when the PACeS model
held. Direct estimates are also imprecise for small states: a PES of $45{,}000$ persons gave RMSEs of $46$--$96\%$ in
the four smallest (Section~6.2), and could not support a direct Indigenous estimate in three of them (Section~7). Estimates below the state level would need the area odds ratios to be pooled, by the Mantel--Haenszel
estimator (Mantel and Haenszel 1959) when the areas share an odds ratio, or by a Fay--Herriot model for $\log\zeta$
(Fay and Herriot 1979; Datta and Lahiri 2000) when they do not; these are outside the scope of this paper.

\paragraph{Variance and linkage error.} This paper does not develop variance estimation or correct for census--list linkage
error. For variance, $D$ is fixed, so the variance of the PACeS estimator on the log scale is that of $\log\hat\zeta_R$,
which any design-based method for the PES, such as replicate weights, can estimate; for a simple random sample it
is about $\sum_{c,s}1/\mathrm E(\hat R_{cs})$ (Woolf 1955), dominated by cell $00$, which is why direct estimates are
unreliable for small domains (Supplementary Material, Section~S1). For linkage, missed links move people from cell $11$ to
cells $10$ and $01$ and make $D$ too high; missed and false links can be corrected by the iterated parametric
bootstrap of Tam, Wang, Rambaldi and Tao (2026). How either affects the bracket is left for further work.

\section*{Data Availability Statement}

The simulation population used in Sections~5 to 7 is derived from the census reference file of the Australian
Bureau of Statistics (ABS), which is available only to authorised users; readers who wish to use it should apply to
the ABS. From this file we simulated a census file with miscounts and an administrative list, and drew the PES
samples. Readers who have the ABS's approval to use the census reference file may request the simulated data and the
code from the corresponding author.

\section*{References}

\begin{list}{}{\leftmargin=2em \itemindent=-2em \itemsep=0pt \parsep=0pt}
\item Bartlett, M. S. (1935), ``Contingency Table Interactions,'' \emph{Supplement to the Journal of the Royal
Statistical Society}, 2, 248--252. doi:10.2307/2983639.
\item Bell, W. R. (1993), ``Using Information from Demographic Analysis in Post-Enumeration Survey Estimation,''
\emph{Journal of the American Statistical Association}, 88, 1106--1118. doi:10.1080/01621459.1993.10476381.
\item Bishop, Y. M. M., Fienberg, S. E., and Holland, P. W. (1975), \emph{Discrete Multivariate Analysis: Theory and
Practice}, Cambridge, MA: MIT Press.
\item Chipperfield, J., Brown, J., and Bell, P. (2017), ``Estimating the Count Error in the Australian Census,''
\emph{Journal of Official Statistics}, 33, 43--59. doi:10.1515/jos-2017-0003.
\item Darroch, J. N., Fienberg, S. E., Glonek, G. F. V., and Junker, B. W. (1993), ``A Three-Sample Multiple-Recapture
Approach to Census Population Estimation with Heterogeneous Catchability,'' \emph{Journal of the American Statistical
Association}, 88, 1137--1148. doi:10.1080/01621459.1993.10476387.
\item Datta, G. S., and Lahiri, P. (2000), ``A Unified Measure of Uncertainty of Estimated Best Linear Unbiased
Predictors in Small Area Estimation Problems,'' \emph{Statistica Sinica}, 10, 613--627.
\item Dulce Rubio, M., and Kennedy, E. H. (2024), ``Population Size Estimation with Many Lists and Heterogeneity: A
Conditional Log-Linear Model Among the Unobserved,'' arXiv:2407.03539. doi:10.48550/arXiv.2407.03539.
\item Emmet, R. L., Benecha, H., Sartore, L., and Craig, B. A. (2024), ``Developing a Triple-System Estimator with
List Dependence and Nonresponse,'' in \emph{JSM Proceedings 2024}, Alexandria, VA: American Statistical Association.
\item Fay, R. E., and Herriot, R. A. (1979), ``Estimates of Income for Small Places: An Application of James--Stein
Procedures to Census Data,'' \emph{Journal of the American Statistical Association}, 74, 269--277.
doi:10.1080/01621459.1979.10482505.
\item Fienberg, S. E. (1972), ``The Multiple Recapture Census for Closed Populations and Incomplete $2^k$ Contingency
Tables,'' \emph{Biometrika}, 59, 591--603. doi:10.1093/biomet/59.3.591.
\item Graham, P., Varn, L., Hendtlass, M., Green, R., and Richens, A. (2024), ``Bayesian Dual Systems Population
Estimation for Small Domains,'' \emph{Statistics Surveys}, 18, 1--81. doi:10.1214/23-SS146.
\item Greenfield, C. C., and Tam, S. M. (1976), ``A Simple Approximation for the Upper Limit to the Value of a
Missing Cell in a $2\times2$ Contingency Table,'' \emph{Journal of the Royal Statistical Society, Series A},
139, 96--103. doi:10.2307/2344385.
\item Griffin, R. A. (2014), ``Potential Uses of Administrative Records for Triple System Modeling for Estimation of
Census Coverage Error in 2020,'' \emph{Journal of Official Statistics}, 30, 177--189. doi:10.2478/jos-2014-0012.
\item Horowitz, J. L., and Manski, C. F. (2000), ``Nonparametric Analysis of Randomized Experiments with Missing
Covariate and Outcome Data,'' \emph{Journal of the American Statistical Association}, 95, 77--84.
doi:10.1080/01621459.2000.10473902.
\item Imbens, G. W., and Manski, C. F. (2004), ``Confidence Intervals for Partially Identified Parameters,''
\emph{Econometrica}, 72, 1845--1857. doi:10.1111/j.1468-0262.2004.00555.x.
\item Isaki, C. T., and Fuller, W. A. (1982), ``Survey Design Under the Regression Superpopulation Model,''
\emph{Journal of the American Statistical Association}, 77, 89--96. doi:10.1080/01621459.1982.10477770.
\item Kadane, J. B., Meyer, M. M., and Tukey, J. W. (1999), ``Yule's Association Paradox and Ignored Stratum Heterogeneity in Capture--Recapture Studies,'' \emph{Journal of the American Statistical Association}, 94, 855--859. doi:10.1080/01621459.1999.10474190.
\item Kott, P. S., and Chang, T. (2010), ``Using Calibration Weighting to Adjust for Nonignorable Unit Nonresponse,''
\emph{Journal of the American Statistical Association}, 105, 1265--1275. doi:10.1198/jasa.2010.tm09016.
\item Kuha, J., and Skinner, C. J. (1997), ``Categorical Data Analysis and Misclassification,'' in \emph{Survey
Measurement and Process Quality}, eds. L. Lyberg, P. Biemer, M. Collins, E. de Leeuw, C. Dippo, N. Schwarz, and
D. Trewin, New York: Wiley, pp. 633--670. doi:10.1002/9781118490013.ch28.
\item Mantel, N., and Haenszel, W. (1959), ``Statistical Aspects of the Analysis of Data from Retrospective Studies of
Disease,'' \emph{Journal of the National Cancer Institute}, 22, 719--748. doi:10.1093/jnci/22.4.719.
\item Oh, H. L., and Scheuren, F. J. (1983), ``Weighting Adjustment for Unit Nonresponse,'' in \emph{Incomplete Data in
Sample Surveys, Vol. 2}, eds. W. G. Madow, I. Olkin, and D. B. Rubin, New York: Academic Press, pp. 143--184.
\item Rubin, D. B. (1976), ``Inference and Missing Data,'' \emph{Biometrika}, 63, 581--592.
doi:10.1093/biomet/63.3.581.
\item S\"arndal, C.-E., Swensson, B., and Wretman, J. (1992), \emph{Model Assisted Survey Sampling}, New York:
Springer. doi:10.1007/978-1-4612-4378-6.
\item Stoye, J. (2009), ``More on Confidence Intervals for Partially Identified Parameters,'' \emph{Econometrica},
77, 1299--1315. doi:10.3982/ECTA7347.
\item Sun, J., Van Baelen, L., Plettinckx, E., and Crawford, F. W. (2023), ``Dependence-Robust Confidence Intervals
for Capture--Recapture Surveys,'' \emph{Journal of Survey Statistics and Methodology}, 11, 1133--1154.
doi:10.1093/jssam/smac031.
\item Tam, S.-M., Wang, M., Rambaldi, A., and Tao, D. (2026), ``On Linkage Bias-Correction for Estimators Using
Iterated Bootstraps,'' \emph{International Statistical Review}, published online 1 April 2026.
doi:10.1111/insr.70032.
\item van der Heijden, P. G. M., Cruyff, M., Smith, P. A., Bycroft, C., Graham, P., and Matheson-Dunning, N. (2022),
``Multiple System Estimation Using Covariates Having Missing Values and Measurement Error: Estimating the Size of the
M\=aori Population in New Zealand,'' \emph{Journal of the Royal Statistical Society, Series A}, 185, 156--177.
doi:10.1111/rssa.12731.
\item Whittemore, A. S. (1978), ``Collapsibility of Multidimensional Contingency Tables,'' \emph{Journal of the Royal
Statistical Society, Series B}, 40, 328--340. doi:10.1111/j.2517-6161.1978.tb01046.x.
\item Woolf, B. (1955), ``On Estimating the Relation Between Blood Group and Disease,'' \emph{Annals of Human
Genetics}, 19, 251--253. doi:10.1111/j.1469-1809.1955.tb01348.x.
\item Zaslavsky, A. M., and Wolfgang, G. S. (1990), ``Triple-System Modeling of Census, Post-Enumeration Survey, and
Administrative-List Data,'' in \emph{Proceedings of the Survey Research Methods Section}, Alexandria, VA: American
Statistical Association, pp. 668--673.
\item Zaslavsky, A. M., and Wolfgang, G. S. (1993), ``Triple-System Modeling of Census, Post-Enumeration Survey, and
Administrative-List Data,'' \emph{Journal of Business and Economic Statistics}, 11, 279--288.
doi:10.1080/07350015.1993.10509955.
\end{list}

\end{document}

\doublespacing
\raggedright
\setlength{\parindent}{2em}

\begin{center}
{\Large\bf Supplementary Material for ``Bounding the Population Missed by a Census and an Administrative List, Using a
Post-Enumeration Survey with Non-response''}

\vspace{0.75em}
{\large Siu-Ming Tam\\ Tam Data Advisory Pty Ltd}
\end{center}

Results labelled with letters, Lemmas A--C and Corollary D, are created in this Supplement to prove the equations,
lemmas, propositions, theorems and corollaries of the paper. Equation numbers (1)--(5), and numbered lemmas,
propositions, theorems and corollaries, refer to the paper. Section S1 gives the asymptotic framework, Lemma A
and the proofs of (1) and (2); Section S2 the proofs of Lemmas 1 and 2, Proposition 1, Corollaries 1 and 2 and
Theorem 1; Section S3 the PREG weights, Lemmas B and C, Corollary D and the proofs of Theorem 2 and Corollary 3;
Sections S4 and S5 further simulation results.

%==================================================================================================================
\section{Asymptotic Framework and Consistency of the Cell Totals}

Following Isaki and Fuller (1982), consider a sequence of populations and PES designs with population size
$N\to\infty$ and PES sample size $n\to\infty$. Within each population the list counts $N_{11}$, $N_{10}$ and $N_{01}$
are fixed and known; only the PES totals are random. Assume:
\begin{enumerate}
  \item[(A1)] (cells do not vanish) $N_{cs}/N\to p_{cs}>0$ for each cell;
  \item[(A2)] (response bounded away from zero) $\rho_i\ge\rho_{\min}>0$ for all $i$;
  \item[(A3)] (bounded weights) $d_i\le KN/n$ for all $i$;
  \item[(A4)] (design consistency) for any variable with $|y_i|\le1$,
  $\mathrm{Var}_p\big(\sum_{i\in\mathcal S}d_iy_i\big)\le CN^2/n$.
\end{enumerate}
(A4) is the standard condition for a Horvitz--Thompson total; simple random, stratified and most multistage designs
satisfy it.

\paragraph{Proof of (1).} By the independence of response given $\mathcal S$ and the design-unbiasedness of the
Horvitz--Thompson total applied to $\rho_i$,
$\mathrm E(\hat R_{cs})=\mathrm E_p\{\mathrm E_q(\sum_{i\in\mathcal S_{cs}}d_iI_i\mid\mathcal S)\}
=\mathrm E_p(\sum_{i\in\mathcal S_{cs}}d_i\rho_i)=\sum_{i\in U_{cs}}\rho_i=N_{cs}\rho_{cs}$, where
$\mathcal S_{cs}=\mathcal S\cap U_{cs}$. Using the cell average $\rho_{cs}$ instead of the individual $\rho_i$ loses
nothing: $\mathrm E(\hat R_{00})/\rho_{00}=N_{00}$ exactly, whatever the variation of $\rho_i$ within the cell. The usual
non-response-adjusted total $\sum d_iI_i/\rho_i$ is not available, because the $\rho_i$ are unknown and $\rho_{00}$ is
not identified; the estimators of the paper make the adjustment at cell level instead, and $\widehat N_{00}(\lambda)$
is the weighting-class estimator of $N_{00}$ with the extrapolated rate $\hat\rho_{00}(\lambda)$.

\begin{lemma}[consistency of the cell totals]\label{lem:cons}
Under (A1)--(A4), for each cell $(c,s)$,
\[
  \frac{\mathrm{Var}(\hat R_{cs})}{\{\mathrm E(\hat R_{cs})\}^2}\le
  \frac{1}{n\rho_{\min}^2}\Big(\frac{C}{p_{cs}^2}+\frac{K}{4p_{cs}}\Big)\{1+o(1)\}=O(n^{-1}),
\]
and hence $\hat R_{cs}/\mathrm E(\hat R_{cs})\to1$ in mean square and in probability.
\end{lemma}

\begin{proof}
Decompose the variance over the two phases:
$\mathrm{Var}(\hat R_{cs})=\mathrm{Var}_p\{\mathrm E_q(\hat R_{cs}\mid\mathcal S)\}+\mathrm E_p\{\mathrm{Var}_q(\hat R_{cs}\mid\mathcal S)\}$.
\emph{Design term.} $\mathrm E_q(\hat R_{cs}\mid\mathcal S)=\sum_{i\in\mathcal S}d_iy_i$ with
$y_i=\rho_i\,1(i\in U_{cs})$, so $|y_i|\le1$ and, by (A4), the term is at most $CN^2/n$.
\emph{Response term.} Given $\mathcal S$ the $I_i$ are independent, so
$\mathrm{Var}_q(\hat R_{cs}\mid\mathcal S)=\sum_{i\in\mathcal S_{cs}}d_i^2\rho_i(1-\rho_i)$. Its design expectation is
$\sum_{i\in U_{cs}}d_i\rho_i(1-\rho_i)\le(KN/n)(N_{cs}/4)$ by (A3).
\emph{Relative variance.} By (1) and (A2), $\{\mathrm E(\hat R_{cs})\}^2\ge(N_{cs}\rho_{\min})^2$. Dividing the two
bounds by this and using $N/N_{cs}\to1/p_{cs}$ gives the bound, and Chebyshev's inequality completes the proof.
\end{proof}

\paragraph{Proof of (2).} Since $R_{cs}=N_{cs}\rho_{cs}$,
$R_{11}R_{00}/(R_{10}R_{01})=\zeta\,\rho_{11}\rho_{00}/(\rho_{10}\rho_{01})$. By Lemma~\ref{lem:cons},
$\hat R_{cs}/R_{cs}\to1$ in probability for each cell, and $\hat\zeta_R/\zeta_R$ is a continuous function of these four
ratios where $\hat R_{10},\hat R_{01}>0$, so $\hat\zeta_R/\zeta_R\to1$ in probability by the continuous mapping
theorem. This is a statement about the limit, not the expectation: $\hat\zeta_R$ is a ratio of random totals, and
$\mathrm E(\hat\zeta_R)$ differs from $\zeta_R$ by a ratio-estimator bias of order $n^{-1}$.

\paragraph{Small domains.} Lemma~\ref{lem:cons} holds for any fixed domain, but its bound is useful only when it is
small. Under simple random sampling within a domain, let $e_{cs}$ be the expected number of respondents in cell
$(c,s)$. The respondent counts are approximately independent Poisson variables, so the coefficient of variation of
$\hat R_{cs}$ is about $1/\sqrt{e_{cs}}$, and by the delta method
$\mathrm{Var}(\log\hat\zeta_R)\approx\sum_{c,s}1/e_{cs}$ (Woolf 1955), which $1/e_{00}$ dominates; $e_{00}=10$ gives a
coefficient of variation of $32\%$. Because $\hat R_{10}$ and $\hat R_{01}$ are in the denominator, the relative bias
of $\hat\zeta_R$ is about $1/e_{10}+1/e_{01}$, upward, and when $e_{00}$ is about $3$ or less there is a material
probability, about $\exp(-e_{00})$, that $\hat R_{00}=0$. This is why direct estimates are unreliable below the level
for which the PES is designed.

\paragraph{Variance estimation.} The linearisation of $\log\hat\zeta_R$ is the weighted total over the respondents of
$u_i=\sum_{c,s}\epsilon_{cs}1(i\in U_{cs})/\hat R_{cs}$, with $\epsilon_{cs}=+1$ for cells $11$ and $00$ and $-1$ for
cells $10$ and $01$, so any design-based variance estimator for the PES applies; replicate weights are simplest. $D$
is fixed, so $\mathrm{Var}(\log\widehat N^{\mathrm P}_{00})=\mathrm{Var}(\log\hat\zeta_R)$. For the TSE and with PREG weights, the same
applies: the estimator is recomputed in each replicate.

%==================================================================================================================
\section{Proofs for Sections 3 and 4}

\paragraph{Forms of (C$_0$).} Dividing (C$_0$) in the two possible ways gives $\rho_{11}/\rho_{10}=\rho_{01}/\rho_{00}$
and $\rho_{11}/\rho_{01}=\rho_{10}/\rho_{00}$. If $\rho_{cs}=\alpha_c\beta_s$, then
$\rho_{11}\rho_{00}=\alpha_1\beta_1\alpha_0\beta_0=\rho_{10}\rho_{01}$. Conversely, if (C$_0$) holds, take
$\alpha_1=\rho_{11}$, $\alpha_0=\rho_{01}$, $\beta_1=1$ and $\beta_0=\rho_{10}/\rho_{11}$; then $\alpha_c\beta_s=\rho_{cs}$
for the three listed cells, and $\alpha_0\beta_0=\rho_{01}\rho_{10}/\rho_{11}=\rho_{00}$ by (C$_0$). The same argument
on the odds gives the forms of (C$_1$).

\paragraph{The census--PES dual-system estimator.} Collapse the list dimension: let $N_{c+}=N_{c1}+N_{c0}$ and
$\hat R_{c+}=\hat R_{c1}+\hat R_{c0}$, so that $N_{1+}$ is the census count and $\mathrm E(\hat R_{c+})=N_{c+}\bar\rho_c$,
where $\bar\rho_c=(N_{c1}\rho_{c1}+N_{c0}\rho_{c0})/N_{c+}$ is the PES response rate of people with census
status $c$, averaged over list status. The census--PES table has
respondent cells $\hat R_{1+}$ and $\hat R_{0+}$, the census-counted non-respondents $N_{1+}-\hat R_{1+}$, and
an unobserved cell, estimated by assuming PES response independent of census status. The estimator of the total is
\[
  N_{1+}+\hat R_{0+}+\frac{(N_{1+}-\hat R_{1+})\hat R_{0+}}{\hat R_{1+}}
  =N_{1+}\,\frac{\hat R_{1+}+\hat R_{0+}}{\hat R_{1+}} ,
\]
the census count divided by the estimated coverage. By Lemma~\ref{lem:cons} and the continuous mapping theorem it
converges to $N_{1+}(N_{1+}\bar\rho_1+N_{0+}\bar\rho_0)/(N_{1+}\bar\rho_1)=N_{1+}+N_{0+}\bar\rho_0/\bar\rho_1$, which equals $N_{1+}+N_{0+}$
if and only if $\bar\rho_0=\bar\rho_1$.

\paragraph{Proof of Lemma 1 (weight invariance).} (a) The factor multiplies $\hat R_{11}\hat R_{00}$ by $a_1b_1a_0b_0$ and
$\hat R_{10}\hat R_{01}$ by $a_1b_0a_0b_1$, the same product. (b) By definition $\rho_{cs}=\alpha_c\beta_sm_{cs}$, and the
$\alpha$ and $\beta$ factors cancel in $\psi$ as in (a). If the distribution of $v$ in cell $(c,s)$ depends on $c$ only,
then $m_{cs}=a_c$ for some $a_1,a_0$, and $m_{11}m_{00}=a_1a_0=m_{10}m_{01}$; the case of $s$ only is the same.

\paragraph{The interpretation of (C$_1$) as no three-factor interaction.} The census $\times$ list $\times$ response
table has expected counts $N_{cs}\rho_{cs}$ for respondents and $N_{cs}(1-\rho_{cs})$ for non-respondents. Its census
$\times$ list odds ratio among respondents divided by that among non-respondents is
\[
  \frac{N_{11}\rho_{11}N_{00}\rho_{00}/(N_{10}\rho_{10}N_{01}\rho_{01})}
       {N_{11}(1-\rho_{11})N_{00}(1-\rho_{00})/\{N_{10}(1-\rho_{10})N_{01}(1-\rho_{01})\}}
  =\frac{o_{11}o_{00}}{o_{10}o_{01}},
\]
because the $N_{cs}$ cancel, and no three-factor interaction means that this ratio is $1$.

\paragraph{Derivation of (4) and the three extrapolations.} Moving the three known rates in (C$_\lambda$) to the
right gives $\log\rho_{00}-\lambda\log(1-\rho_{00})=\log\rho^{\mathrm P}-\lambda\log(1-\rho^\infty)$ with the constants
of (3), which is (4). At $\lambda=0$ the right side of (4) is zero, so $\rho_{00}(0)=\rho^{\mathrm P}$. At
$\lambda=1$, (4) is linear in $\rho_{00}$, $\rho_{00}(1-\rho^\infty)=\rho^{\mathrm P}(1-\rho_{00})$, so
$\rho^{\mathrm T}=\rho^{\mathrm P}/(1-\rho^\infty+\rho^{\mathrm P})$ and
$\rho^{\mathrm T}/(1-\rho^{\mathrm T})=\rho^{\mathrm P}/(1-\rho^\infty)=o_{10}o_{01}/o_{11}$. Dividing (C$_\lambda$) by
$\lambda$ and letting $\lambda\to\infty$ gives $(1-\rho_{11})(1-\rho_{00})=(1-\rho_{10})(1-\rho_{01})$, whose solution
is $\rho^\infty$; Lemma~2 confirms the limit.

\paragraph{The target of the family.} No response condition is used. By Lemma~\ref{lem:cons},
$\hat R_{cs}/R_{cs}\to1$ in probability in all four cells, where $R_{cs}=N_{cs}\rho_{cs}$ and $\rho_{00}$ is the true
response rate of cell $00$; so $\hat\rho_{cs}=\hat R_{cs}/N_{cs}\to\rho_{cs}$ for the three listed cells. The function
$g_\lambda(x)=\log x-\lambda\log(1-x)$ is continuous and strictly increasing on $(0,1)$, so the root of (4), the
solution of $g_\lambda(\rho)=g_\lambda(\rho_{10})+g_\lambda(\rho_{01})-g_\lambda(\rho_{11})$, is a continuous function
of the three listed rates (by the implicit function theorem, as in the proof of Proposition~1 below). By the
continuous mapping theorem $\hat\rho_{00}(\lambda)\to\rho_{00}(\lambda)$, and hence
\[
  \widehat N_{00}(\lambda)=\frac{\hat R_{00}}{\hat\rho_{00}(\lambda)}\ \to\ \frac{N_{00}\rho_{00}}{\rho_{00}(\lambda)}=N_{00}(\lambda)
\]
in the sense $\widehat N_{00}(\lambda)/N_{00}(\lambda)\to1$, whatever the response mechanism. Since (4) has one root,
$N_{00}(\lambda)=N_{00}$ if and only if $\rho_{00}$ solves (4), that is, if and only if (C$_\lambda$) holds. At
$\lambda=0$, since $\rho_{00}(0)=\rho^{\mathrm P}$,
$N_{00}(0)=N_{00}\rho_{00}\rho_{11}/(\rho_{10}\rho_{01})=\zeta D\psi=\zeta_RD$, the target of the PACeS estimator.

\paragraph{Proof of Proposition 1 (family members).} (i) $\hat\rho^{\mathrm P}=\hat\rho_{10}\hat\rho_{01}/\hat\rho_{11}
=\hat R_{10}\hat R_{01}N_{11}/(\hat R_{11}N_{10}N_{01})$, so
$\widehat N_{00}(0)=\hat R_{00}/\hat\rho^{\mathrm P}=\hat\zeta_RD$.
(ii) Solving $\hat Q_{11}\hat Q_{00}/(\hat Q_{10}\hat Q_{01})=\hat\zeta_R$ gives
$\hat Q_{00}=\hat R_{00}\,\hat o_{11}/(\hat o_{10}\hat o_{01})$, where $\hat o_{cs}=\hat R_{cs}/\hat Q_{cs}
=\hat\rho_{cs}/(1-\hat\rho_{cs})$. Since $\hat o_{10}\hat o_{01}/\hat o_{11}=\hat\rho^{\mathrm T}/(1-\hat\rho^{\mathrm T})$,
$\widehat N_{00}^{\mathrm{TSE}}=\hat R_{00}\{1+(1-\hat\rho^{\mathrm T})/\hat\rho^{\mathrm T}\}=\hat R_{00}/\hat\rho^{\mathrm T}
=\widehat N_{00}(1)$.
(iii) $\widehat N_{00}(\lambda)=(\hat R_{00}/\hat\rho^{\mathrm P})\,\hat\rho^{\mathrm P}/\hat\rho_{00}(\lambda)
=\hat\tau(\lambda)\widehat N^{\mathrm P}_{00}$ by (i). At $\lambda=1$,
$\hat\tau(1)=\hat\rho^{\mathrm P}/\hat\rho^{\mathrm T}=1-\hat\rho^\infty+\hat\rho^{\mathrm P}$.
(iv) $\tau(\lambda)=\rho^{\mathrm P}/\rho_{00}(\lambda)=\rho_{10}\rho_{01}/\{\rho_{11}\rho_{00}(\lambda)\}$, the
reciprocal of $\psi$ with $\rho_{00}(\lambda)$ in place of $\rho_{00}$.
With other consistent estimates of the listed rates, such as within-sample rates, $\hat\rho^{\mathrm P}$ and
$\hat\rho^\infty$ are consistent by the continuous mapping theorem, and $\hat\rho_{00}(\lambda)$, the root of
$f(\rho,\lambda)=0$ in the proof of Lemma~2, is a continuous function of them by the implicit function theorem, since
$\partial f/\partial\rho>0$. So (i)--(iii) hold in the limit. Corollary~1 follows from (iii) at $\lambda=1$.

\paragraph{Proof of Lemma 2 (monotonicity).} Let $f(\rho,\lambda)=\log(\rho/\rho^{\mathrm P})-\lambda\log\{(1-\rho)/(1-\rho^\infty)\}$.
\emph{Existence.} For fixed $\lambda\ge0$, $\partial f/\partial\rho=1/\rho+\lambda/(1-\rho)>0$, so $f$ has at most
one root; $f\to-\infty$ as $\rho\downarrow0$, and for $\lambda>0$, $f\to+\infty$ as $\rho\uparrow1$. For $\lambda=0$
the root is $\rho^{\mathrm P}\in(0,1)$.
\emph{Monotonicity.} Suppose $\rho^{\mathrm P}>\rho^\infty$. Then $f(\rho^{\mathrm P},\lambda)\ge0$, and if
$\rho^\infty>0$, $f(\rho^\infty,\lambda)<0$, so the root lies in $(\max(\rho^\infty,0),\rho^{\mathrm P}]$.
Differentiating $f(\rho_{00}(\lambda),\lambda)=0$ in $\lambda$,
\[
  \rho_{00}'(\lambda)\Big\{\frac1{\rho_{00}}+\frac{\lambda}{1-\rho_{00}}\Big\}=\log\frac{1-\rho_{00}(\lambda)}{1-\rho^\infty}<0 ,
\]
since $\rho_{00}(\lambda)>\rho^\infty$. The case $\rho^{\mathrm P}<\rho^\infty$ is the mirror image, and if they are
equal, $\rho^{\mathrm P}$ solves (4) for every $\lambda$.
\emph{Direction.} $\rho^{\mathrm P}>\rho^\infty$ means
$\rho_{10}\rho_{01}/\rho_{11}+(1-\rho_{10})(1-\rho_{01})/(1-\rho_{11})>1$. Multiplying by $\rho_{11}(1-\rho_{11})$ and
expanding, the terms in $\rho_{10}\rho_{01}\rho_{11}$ cancel and the inequality becomes
$(\rho_{11}-\rho_{10})(\rho_{11}-\rho_{01})>0$.
\emph{Limit.} $\rho_{00}(\lambda)$ is monotone and bounded, with limit $L$. Dividing (4) by $\lambda$,
$\log\{(1-\rho_{00}(\lambda))/(1-\rho^\infty)\}=\lambda^{-1}\log\{\rho_{00}(\lambda)/\rho^{\mathrm P}\}$. If $L>0$ the right
side tends to $0$, so $L=\rho^\infty$. If $\rho^\infty>0$, $\rho_{00}(\lambda)$ lies between $\rho^\infty$ and
$\rho^{\mathrm P}$, so $L>0$ and $L=\rho^\infty$. If $\rho^\infty\le0$, $L>0$ would give $L=\rho^\infty\le0$, a
contradiction, so $L=0$.

\paragraph{Proof of Theorem 1 (the bracket).} $N_{00}(\lambda)=N_{00}\rho_{00}/\rho_{00}(\lambda)$ is a decreasing function of
$\rho_{00}(\lambda)$ and equals $N_{00}$ when $\rho_{00}(\lambda)=\rho_{00}$. If $\rho_{00}$ lies between
$\rho_{00}(0)$ and $\rho_{00}(1)$, then $N_{00}$ lies between $N_{00}(0)$ and $N_{00}(1)$. If (C$_{\lambda^*}$) holds,
$\rho_{00}=\rho_{00}(\lambda^*)$, which lies between $\rho_{00}(0)$ and $\rho_{00}(1)$ by Lemma~2. Conversely, $\rho_{00}(\lambda)$ is continuous in $\lambda$ (implicit function theorem, since
$\partial f/\partial\rho>0$), so by the intermediate value theorem every value between $\rho_{00}(0)$ and
$\rho_{00}(1)$ is $\rho_{00}(\lambda^*)$ for some $\lambda^*\in[0,1]$; if the true $\rho_{00}$ is such a value,
(C$_{\lambda^*}$) holds. The two conditions of Theorem~1 are therefore equivalent. In the usual case
$\rho_{00}(1)\le\rho_{00}(0)$, so $N_{00}(0)\le N_{00}(1)$.

\paragraph{The bound on the bias of the PACeS estimator.} By (2), $N_{00}(0)=\psi N_{00}$, and by Proposition~1(iv),
$N_{00}(1)=N_{00}(0)/\psi(1)$. In the usual case Theorem~1 gives $\psi N_{00}\le N_{00}\le\psi N_{00}/\psi(1)$, so
$\psi(1)\le\psi\le1$, with $1-\psi(1)=(\rho^{\mathrm P}-\rho^\infty)/(1+\rho^{\mathrm P}-\rho^\infty)$.

\paragraph{The outer bracket.} In the usual case $\rho^{\mathrm P}=\rho_{10}\cdot\rho_{01}/\rho_{11}
<\min(\rho_{10},\rho_{01})\le\rho^{\mathrm W}$. Since the target $N_{00}\rho_{00}/\rho$ decreases in the assumed
$\rho$, $\rho_{00}(1)\le\rho_{00}\le\rho^{\mathrm W}$ implies $N_{00}^{\mathrm W}\le N_{00}\le N_{00}(1)$. The
estimator $\widehat N^{\mathrm W}_{00}$ is Zaslavsky and Wolfgang's (1993) ``DSE $(E\cap P)\times A$'' with the PES in
place of their administrative lists: their
$x_{000}=x_{001}(x_{100}+x_{010})/(x_{101}+x_{011})$ is
$\hat Q_{00}=\hat R_{00}(\hat Q_{10}+\hat Q_{01})/(\hat R_{10}+\hat R_{01})$, and adding $\hat R_{00}$ gives
$\widehat N^{\mathrm W}_{00}$ because $\hat R_{cs}+\hat Q_{cs}=N_{cs}$ in the listed cells.

\paragraph{The member $\lambda=2$.} $\rho_{00}(2)$ is the root of (4) at $\lambda=2$, found by bisection since $f$ is
increasing in $\rho$. In the example of Section~3, $\rho_{00}(2)=0.417$, so
$N_{00}(2)=N_{00}(0)\rho^{\mathrm P}/\rho_{00}(2)=1.44\,N_{00}(0)$.

\paragraph{Proof of Corollary 2 (hull interval).} (a) In the usual case, $N_{00}(0)\le N_{00}\le N_{00}(1)$, and $H$ can miss $N_{00}$
in only two ways: $N_{00}<\min(L_{\mathrm P},L_{\mathrm T})$, which implies $N_{00}(0)<L_{\mathrm P}$, or
$N_{00}>\max(U_{\mathrm P},U_{\mathrm T})$, which implies $N_{00}(1)>U_{\mathrm T}$. Hence
$\Pr(N_{00}\notin H)\le\Pr\{N_{00}(0)<L_{\mathrm P}\}+\Pr\{N_{00}(1)>U_{\mathrm T}\}\to\alpha$. The other case is the
same with the two estimators swapped. This uses only the tail probabilities of the two intervals.
(b) If $N_{00}(0)<N_{00}<N_{00}(1)$, $H$ misses $N_{00}$ only if $L_{\mathrm P}$ lies more than the fixed distance
$N_{00}-N_{00}(0)$ above its target, or $U_{\mathrm T}$ more than $N_{00}(1)-N_{00}$ below its target. The standard
errors go to zero at rate $n^{-1/2}$, so both probabilities tend to zero. For a Wald interval, with
$d=N_{00}-N_{00}(0)$, $\Pr(L_{\mathrm P}>N_{00})=\Pr(Z>z_{1-\alpha/2}+d/\mathrm{SE})$, which tends to $0$ when $d>0$
and equals $\alpha/2$ for every $n$ when $d=0$. So the coverage tends to $1$ inside the bracket, to $1-\alpha/2$ at
one end, and to $1-\alpha$ only when the bracket has zero width and the two intervals move together.

\paragraph{The Imbens--Manski interval.} With $\hat\eta_l\le\hat\eta_u$ the two estimates on the log scale,
$\mathrm{SE}_l$, $\mathrm{SE}_u$ their standard errors and $\hat\Delta=\hat\eta_u-\hat\eta_l$, their interval is
$[\hat\eta_l-c\,\mathrm{SE}_l,\ \hat\eta_u+c\,\mathrm{SE}_u]$, where $c$ solves
$\Phi\{c+\hat\Delta/\max(\mathrm{SE}_l,\mathrm{SE}_u)\}-\Phi(-c)=1-\alpha$. The constant $c$ moves from
$z_{1-\alpha/2}$ when $\hat\Delta=0$ towards $z_{1-\alpha}$ when the bracket is wide, from $1.96$ to $1.645$ at 95\%,
so $H$ is longer by at most $0.31$ standard errors at each end.

%==================================================================================================================
\section{PREG Weights (Section 5)}

In this section a sum without a subscript runs over the PES respondents.

\begin{lemma}[PREG as an $N/R$ factor]\label{lem:preg}
Let $z_i$ be the vector of indicators of the groups $z=1,\dots,Z$, recorded by the PES, and let $x_i=c_iz_i$, where
$c_i=1$ if the census counted person $i$, and let $\hat R_{1+}(z)>0$ for every $z$. Then, for every variable $t$, the
PREG estimator of Chipperfield, Brown and Bell (2017, eq.~(13)),
\[
  \hat T(\mathrm{PREG})=\sum d_it_i+\Big(X-\sum d_ix_i\Big)^{\!\top}\Big(\sum d_iz_ix_i^{\top}\Big)^{-1}\sum d_iz_it_i,
\]
with benchmarks $X=(N_{1+}(1),\dots,N_{1+}(Z))^{\top}$, equals $\sum d_i\,\hat g(z_i)\,t_i$ with
$\hat g(z)=N_{1+}(z)/\hat R_{1+}(z)$.
\end{lemma}

\begin{proof}
Each person is in one group, so $z_ix_i^{\top}=c_iz_iz_i^{\top}$ and $\sum d_iz_ix_i^{\top}$ is diagonal with $z$th
entry $\hat R_{1+}(z)$. The $z$th entry of $\sum d_iz_it_i$ is $\hat T_t(z)=\sum_{z_i=z}d_it_i$, and that of
$\sum d_ix_i$ is $\hat R_{1+}(z)$. Hence
$\hat T(\mathrm{PREG})=\sum_z[\hat T_t(z)+\{N_{1+}(z)-\hat R_{1+}(z)\}\hat T_t(z)/\hat R_{1+}(z)]
=\sum_z\hat g(z)\hat T_t(z)$.
\end{proof}

The factor does not depend on $c_i$: census-counted and census-missed respondents in the same group get the same
adjustment, as Chipperfield et al.\ (2017, p.~51) note. Taking $t_i$ to be the indicator of cell $(c,s)$ gives the
PREG-weighted respondent totals $\hat R^g_{cs}$. Taking $t_i=1$ for everyone, the PREG estimate of the size of group $z$ is
$N_{1+}(z)\{\hat R_{1+}(z)+\hat R_{0+}(z)\}/\hat R_{1+}(z)$, the census--PES dual-system estimator of
Section~S2 within $z$, which therefore converges to $N_{1+}(z)+N_{0+}(z)\bar\rho_0(z)/\bar\rho_1(z)$.

\begin{lemma}[PREG when the census classification differs]\label{lem:pregiv}
Let each census-counted person be recorded by the census in one class $x\in\{1,\dots,Z\}$, and let $x_i=c_iu_i$, where
$u_i$ is the vector of indicators of the census class. Let $\hat M(x,z)$ be the weighted number of respondents whom the
census counted in class $x$ and the PES recorded in group $z$, and let the matrix $\hat M$ be invertible. With
benchmarks $X=(N_C(1),\dots,N_C(Z))^{\top}$, the PREG estimator equals $\sum d_i\hat g(z_i)t_i$, where the
$\hat g(z)$ solve (5).
\end{lemma}

\begin{proof}
Let $\hat{\mathbf T}_t$ be the vector of the $\hat T_t(z)$ and $\mathbf 1$ the vector of ones. Then
$\sum d_it_i=\mathbf 1^{\top}\hat{\mathbf T}_t$, $\sum d_iz_it_i=\hat{\mathbf T}_t$, $\sum d_iz_ix_i^{\top}=\hat M^{\top}$
and $\sum d_ix_i=\hat M\mathbf 1$, so
\[
  \hat T(\mathrm{PREG})=\mathbf 1^{\top}\hat{\mathbf T}_t+\big(X-\hat M\mathbf 1\big)^{\top}\big(\hat M^{\top}\big)^{-1}
  \hat{\mathbf T}_t=X^{\top}\big(\hat M^{\top}\big)^{-1}\hat{\mathbf T}_t=\sum_z\hat g(z)\,\hat T_t(z),
\]
with $\hat g=\hat M^{-1}X$, which is (5).
\end{proof}

\paragraph{Example.} Suppose, unrealistically, that there is no sampling error. Let the census-counted be 900 employed
($E$) and 100 unemployed ($U$) by PES classification, with respondent totals $\hat R_{1+}(E)=810$ and
$\hat R_{1+}(U)=60$. The true factors are $900/810=1.111$ and $100/60=1.667$. The census records 2\% of the
PES-employed as unemployed and 30\% of the PES-unemployed as employed, so with rows the PES groups and columns the
census classes the misclassification matrix is
\[
  P=\begin{pmatrix}0.98&0.02\\0.30&0.70\end{pmatrix},
\]
and the census counts are $N_C(E)=912$ and $N_C(U)=88$; only these are observed. The respondent table, with rows the
census classes and columns the PES groups, is
\[
  \hat M=\begin{pmatrix}0.98(810)&0.30(60)\\0.02(810)&0.70(60)\end{pmatrix}
  =\begin{pmatrix}793.8&18\\16.2&42\end{pmatrix},
\]
so (5) is $793.8\,\hat g(E)+18\,\hat g(U)=912$ and $16.2\,\hat g(E)+42\,\hat g(U)=88$, with solution
$\hat g(E)=1.111$ and $\hat g(U)=1.667$, the true factors. The naive factors, $912/810=1.126$ and $88/60=1.467$, are
$12\%$ too low for the unemployed. With sampling error the true factors cannot be recovered exactly;
Corollary~\ref{cor:iv} shows that the instrumental factors converge to them.

\paragraph{How $P$ is estimated.} Each column of $\hat M$ sums to $\hat R_{1+}(z)$, so
$\hat P_{zx}=\hat M(x,z)/\hat R_{1+}(z)$ is the share of the census-counted respondents in group $z$ whom the census
records in class $x$, and (5) is $\hat P^{\top}\hat{\mathbf N}_{1+}=X$ with $\hat N_{1+}(z)=\hat g(z)\hat R_{1+}(z)$,
so $\hat{\mathbf N}_{1+}=(\hat P^{\top})^{-1}X$: the matrix method of correcting for misclassification (Kuha and
Skinner 1997). It needs no data beyond the PES--census match. In the example, $\hat P=P$. When a group has few
respondents, $\hat P$ can be close to singular, and the factors can be unstable or negative; this is a reason to keep
the groups coarse.

\paragraph{Chipperfield et al.'s condition.} Their eq.~(10) requires, within $z$, PES response to be independent of
census capture. Under Assumption~1 this holds if and only if
$\alpha_1\gamma_1(z)\bar\beta_1(z)=\alpha_0\gamma_0(z)\bar\beta_0(z)$ for every $z$, where
$\bar\beta_c(z)=\{\beta_1N_{c1}(z)+\beta_0N_{c0}(z)\}/N_{c+}(z)$: the census-missed respond at the same average rate as
the census-counted. Theorem~2(b) allows any $\alpha_0/\alpha_1$, because the cross-product ratio cancels $\alpha_c$.

\paragraph{Proof of Theorem 2 (PREG weights).} By (1) within $z$, $\mathrm E\,\hat R_{cs}(z)=\alpha_c\beta_s\gamma_c(z)N_{cs}(z)$, so
$\mathrm E\,\hat R_{1+}(z)=\alpha_1\gamma_1(z)\bar\beta(z)N_{1+}(z)$, and $\hat g(z)/g(z)\to1$ by Lemma~\ref{lem:cons}.
(a) Summing over $z$, $\mathrm E\,\hat R_{cs}=\alpha_c\beta_sB_{cs}N_{cs}$, and the $\alpha\beta$ factors cancel by
Lemma~1(a). (b) Replacing $\hat g(z)$ by $g(z)$,
\[
  \mathrm E\,\hat R^g_{cs}=\sum_z\frac{\alpha_c\beta_s\gamma_c(z)N_{cs}(z)}{\alpha_1\gamma_1(z)\bar\beta(z)}
  =\frac{\alpha_c\beta_s\delta_c}{\alpha_1\bar\beta}\,N_{cs},\qquad \delta_1=1,\ \delta_0=\gamma_0/\gamma_1 ,
\]
which has the form $a_cb_sN_{cs}$, so by Lemma~1(a) the target of $\hat\zeta^g_R$ is $\zeta$. (c) Otherwise
$\mathrm E\,\hat R^g_{0s}\propto\beta_s\sum_z\{\gamma_0(z)/\gamma_1(z)\}N_{0s}(z)/\bar\beta(z)$, which reweights the
groups within the census-missed cells only.

\paragraph{Why the condition on $\bar\beta(z)$.} Write $\ell(z)=N_{11}(z)/N_{1+}(z)$ for the list share of the
census-counted in group $z$, so that $\bar\beta(z)=\beta_0+(\beta_1-\beta_0)\ell(z)$. After weighting, each
respondent in cell $cs$ of group $z$ counts, in expectation,
\[
  g(z)\rho_{cs}(z)=\frac{\alpha_c\gamma_c(z)}{\alpha_1\gamma_1(z)}\cdot\frac{\beta_s}{\bar\beta(z)}
\]
times. The benchmark $N_{1+}(z)$ does not separate people on and not on the list, so the weight divides by the
average list factor $\bar\beta(z)$ of the census-counted, not by $\beta_s$. The first factor is free of $z$ if
$\gamma_0(z)/\gamma_1(z)$ is, the second if $\bar\beta(z)$ is, and then the factors cancel from the odds ratio by
Lemma~1(a). Under Assumption~1, $\bar\beta(z)$ is free of $z$ if and only if $\beta_1=\beta_0$ or $\ell(z)$ is
the same in every group.

\paragraph{Proof of Corollary 3 (post-stratification).} Within each group $z$ the census, the list and the PES
classify everyone alike, so each group is a population to which Sections 3 and 4 of the paper apply. By (2) within
group $z$, the PACeS estimator for the group converges to $\psi(z)N_{00}(z)$, which is $N_{00}(z)$ when (C$_0$)
holds in that group; by Proposition~1(ii) and the target of the family (Section~S2) within the group, the TSE for
the group converges to $N_{00}(z)$ when (C$_1$) holds in it. A finite sum of estimators that converge to their
targets converges to the sum of the targets, so each sum over the groups is consistent for
$N_{00}=\sum_zN_{00}(z)$. No condition links the groups, so none is needed on $\gamma_0/\gamma_1$ or $\bar\beta(z)$.

\begin{corollary}[PREG when the census records $z$ differently]\label{cor:iv}
Let $P_{zx}$ be the proportion of the census-counted in PES group $z$ whom the census records in class $x$. Suppose
this proportion is the same whatever the PES response probability and list status, so that the respondents whom the
census counted are misclassified at the same rates as all the census-counted, and that $P$ is invertible. Then the
solution of (5) satisfies $\hat g(z)/g(z)\to1$, and Theorem~2(b) and (c) hold with these weights. Moreover
$\hat P_{zx}/P_{zx}\to1$ for every $P_{zx}>0$.
\end{corollary}

\begin{proof}
The benchmarks are $N_C(x)=\sum_zN_{1+}(z)P_{zx}$, and by (1) and the assumption,
$\mathrm E\,\hat M(x,z)=P_{zx}\,\mathrm E\,\hat R_{1+}(z)$, that is,
$\mathrm E\,\hat M=P^{\top}\mathrm{diag}\{\mathrm E\,\hat R_{1+}(z)\}$. By Lemma~\ref{lem:cons} applied to each class,
$\hat M(x,z)/\mathrm E\,\hat M(x,z)\to1$. Dividing (5) by $N$ and taking limits gives
$\sum_zP_{zx}\{g(z)\mathrm E\,\hat R_{1+}(z)-N_{1+}(z)\}=0$ for every $x$, whose only solution, since $P$ is
invertible, is $g(z)=N_{1+}(z)/\mathrm E\,\hat R_{1+}(z)$. The solution of (5) is a continuous function of
$\hat M/N$ where $\hat M$ is invertible, so $\hat g(z)/g(z)\to1$. The statement about $\hat P$ follows since
$\hat M(x,z)$ and $\hat R_{1+}(z)$ are each consistent for their expectations.
\end{proof}

\paragraph{The designs of Table 1.} The base response rates are $(\rho_{11},\rho_{10},\rho_{01})=(0.92,0.75,0.80)$,
with $\rho_{00}$ set by (C$_0$), and $\zeta$ is multiplied by $1$, $2$ and $1.5$ for the employed, the unemployed and
those not in the labour force. In Design~A, PES response is multiplied by $m_z=1$, $e^{-1}$ and $e^{-0.7}$ in all four
cells; in Design~B, only in cells $01$ and $00$. In Design~A the part of Theorem~2(b) on $\bar\beta(z)$ does not hold
exactly, because $\beta_1\ne\beta_0$ and the list share among the census-counted differs by $z$, from $0.87$ to $0.92$, so $\bar\beta(z)$ varies by
$1\%$; the residual is $0.01\%$. The census coding of $z$, with rows the PES groups and columns the census classes, both in the order
employed, unemployed, not in the labour force, is
\[
  P_1=\begin{pmatrix}0.95&0.02&0.03\\0.15&0.65&0.20\\0.05&0.03&0.92\end{pmatrix},\qquad
  P_2=\begin{pmatrix}0.90&0.04&0.06\\0.30&0.40&0.30\\0.10&0.05&0.85\end{pmatrix}.
\]

%==================================================================================================================
\section{The Simulation of Section 6.1}

Each population is a mixture of $K=2$, $3$ or $5$ latent classes. Within a class, census capture and list capture are
independent. Across classes, the probabilities of census capture, list capture and PES response are drawn independently
and uniformly from $(0.40,0.999)$, $(0.30,0.999)$ and $(0.30,0.98)$, $K$ values each, and each set is sorted in
decreasing order, so that class 1 is the easiest on all three and class $K$ the hardest. The mixing proportions are drawn from a Dirichlet$(1,\dots,1)$ distribution, so that before
calibration the hardest class holds $1/K$ of the population on average. Populations are described by proportions, so their size does not matter: cell sizes and
response rates, and hence every estimator's target, are computed exactly from the class probabilities and proportions. PES response within a class follows (M1) the
class only; (M2) the class rate multiplied by $a$ if the census misses the person and $b$ if the list does, with
$a,b$ drawn from $(0.70,1)$; or (M3) the class log odds reduced by $\alpha$ and $\beta$, drawn from $(0,1.2)$. Up to
4{,}000 populations satisfying the calibration of Section~6.1 were kept for each mechanism and $K$.

\begin{table}[ht]
\centering
\caption{Relative error (\%) of the target of each end, $N^{\mathrm W}_{00}/N_{00}-1$, $N_{00}(0)/N_{00}-1$ and
$N_{00}(1)/N_{00}-1$: median [5th, 95th percentile].}\label{tab:simerr}
\begin{tabular}{llccc}
\hline
 & $K$ & Z\&W lower end & PACeS lower end & TSE upper end\\
\hline
(M1) & 2 & $-12$ [$-39$, $-1$] & $-3$ [$-26$, $+8$] & $0$ [$-18$, $+52$]\\
     & 3 & $-18$ [$-40$, $-3$] & $-6$ [$-26$, $+10$] & $+1$ [$-18$, $+72$]\\
     & 5 & $-22$ [$-39$, $-8$] & $-6$ [$-24$, $+12$] & $+10$ [$-15$, $+94$]\\
(M2) & 2 & $-24$ [$-44$, $-9$] & $-3$ [$-24$, $+3$] & $+29$ [$-1$, $+124$]\\
     & 3 & $-28$ [$-47$, $-13$] & $-5$ [$-26$, $+5$] & $+35$ [$-2$, $+147$]\\
     & 5 & $-32$ [$-47$, $-17$] & $-8$ [$-24$, $+7$] & $+43$ [$+1$, $+148$]\\
(M3) & 2 & $-31$ [$-61$, $-9$] & $-18$ [$-48$, $-2$] & $-2$ [$-28$, $+26$]\\
     & 3 & $-38$ [$-65$, $-13$] & $-23$ [$-52$, $-3$] & $-2$ [$-28$, $+46$]\\
     & 5 & $-44$ [$-64$, $-19$] & $-26$ [$-50$, $-4$] & $+1$ [$-24$, $+62$]\\
\hline
\end{tabular}
\end{table}

\begin{table}[ht]
\centering
\caption{Sensitivity to the mixing proportions, $K=2$: percentage of populations in which the PACeS estimator is too
high / the TSE is too low / the bracket of Theorem~1 holds, by the population share of the hardest class.}\label{tab:mix}
\begin{tabular}{lccc}
\hline
Share of hardest class & (M1) & (M2) & (M3)\\
\hline
Below 5\%    & 1 / 96 / 3   & 0 / 13 / 86  & 0 / 94 / 6\\
5--10\%      & 9 / 67 / 24  & 6 / 3 / 91   & 0 / 75 / 25\\
10--20\%     & 36 / 26 / 38 & 31 / 0 / 69  & 3 / 31 / 66\\
20--40\%     & 63 / 8 / 29  & 69 / 0 / 31  & 5 / 5 / 89\\
40--60\%     & 97 / 0 / 3   & 96 / 0 / 4   & 10 / 4 / 85\\
Above 60\%   & 100 / 0 / 0  & 100 / 0 / 0  & 5 / 5 / 89\\
\hline
\end{tabular}
\par\smallskip\footnotesize Populations per row (M1/M2/M3): 1202/1600/1493, 1156/1075/1096, 1090/881/942,
452/343/364, 62/67/68, 38/34/37.
\end{table}

Raising the upper end to $\lambda=2$ held the bracket in $25$--$48\%$, $78$--$79\%$ and $58$--$74\%$ of populations
under (M1), (M2) and (M3). Under (M1), in $26$--$63\%$ of the populations with $N_{00}>N_{00}(0)$, no member of the
family reached $N_{00}$.

%==================================================================================================================
\section{State Results for the Other Settings of Section 6.2}

Table~\ref{tab:states2} repeats Table~3 of the paper for the other three settings of $\zeta$, under strong response.
The pattern is the same: each end is nearly unbiased under its own condition in the larger states, with an upward
ratio bias of up to $13\%$ in the smallest; the hull interval covers $N_{00}$ in $94$--$99\%$ of replicates in every
state; and its half-width is $38$--$73\%$ in the four largest states and
$117$--$400\%$ in the four smallest. Applying the national respondent odds ratio to the states' $D$, with $\lambda=0$,
gave biases of $-10\%$ to $+53\%$ for $\zeta=1.2$, $-8\%$ to $+45\%$ for $\zeta=3$, and $-51\%$ to $+137\%$ for
$\zeta$ varying smoothly across areas. The first two show that the national odds ratio is wrong for a state even when
$\zeta$ is the same for every person type: census and list coverage vary across areas, so the state tables are not
proportional to the national one and the odds ratio does not collapse (Whittemore 1978); this is Yule's association paradox, and Kadane, Meyer and Tukey (1999, Theorem~1 and Corollary~1) give the national odds ratio exactly. Under moderate response the
two ends are about $7\%$ apart and the hull intervals are correspondingly narrower.

\begin{table}[ht]
\centering\small
\caption{Design-based simulation, strong response, 1,000 replicates: relative bias / RMSE (\%) of the PACeS estimator
and the TSE, and coverage / half-width (\%) of the 90\% hull interval, by state, for the other settings of
$\zeta$.}\label{tab:states2}
\begin{tabular}{lcccccc}
\hline
 & \multicolumn{3}{c}{PACeS true ($\lambda=0$)} & \multicolumn{3}{c}{TSE true ($\lambda=1$)}\\
Domain & PACeS & TSE & Hull & PACeS & TSE & Hull\\
\hline
\multicolumn{7}{l}{$\zeta=1.2$}\\
National & $0.6/8.0$ & $28.4/30.3$ & 95/29 & $-21.8/22.9$ & $0.0/9.0$ & 95/31\\
NSW & $1.0/14.3$ & $28.6/34.1$ & 95/44 & $-20.9/24.5$ & $1.1/16.7$ & 96/48\\
Vic. & $0.8/17.6$ & $28.5/36.5$ & 94/51 & $-21.4/26.0$ & $0.0/19.2$ & 96/56\\
Qld & $0.8/15.7$ & $28.7/35.3$ & 95/47 & $-22.0/26.0$ & $-0.6/17.9$ & 94/51\\
SA & $1.5/52.7$ & $27.0/71.4$ & 95/183 & $-20.7/49.4$ & $1.7/59.2$ & 98/214\\
WA & $1.9/23.2$ & $30.4/43.0$ & 96/66 & $-21.3/29.0$ & $0.0/25.1$ & 95/73\\
Tas. & $6.7/74.3$ & $33.2/100.9$ & 94/283 & $-17.7/66.8$ & $3.9/79.5$ & 97/316\\
NT & $6.3/53.1$ & $35.4/79.7$ & 96/169 & $-13.8/47.5$ & $9.8/64.8$ & 97/193\\
ACT & $10.8/94.5$ & $37.1/130.7$ & 94/356 & $-17.0/87.6$ & $2.7/104.4$ & 97/392\\
\hline
\multicolumn{7}{l}{$\zeta=3$}\\
National & $0.0/6.4$ & $27.8/29.2$ & 95/26 & $-21.8/22.5$ & $0.0/7.3$ & 95/28\\
NSW & $0.3/11.7$ & $28.0/32.2$ & 96/38 & $-21.6/23.8$ & $0.2/13.1$ & 96/40\\
Vic. & $0.7/14.1$ & $28.1/33.4$ & 95/43 & $-21.6/24.6$ & $-0.2/15.5$ & 95/46\\
Qld & $0.4/13.4$ & $28.2/33.2$ & 96/41 & $-21.2/24.1$ & $1.0/15.2$ & 95/44\\
SA & $4.9/39.1$ & $32.0/60.9$ & 95/117 & $-19.7/38.2$ & $2.8/42.9$ & 96/135\\
WA & $0.2/19.6$ & $27.8/37.9$ & 96/57 & $-20.9/26.3$ & $0.7/21.9$ & 95/61\\
Tas. & $5.1/53.3$ & $31.8/76.0$ & 97/184 & $-16.5/49.8$ & $5.1/59.2$ & 98/215\\
NT & $11.3/50.4$ & $38.5/75.5$ & 96/141 & $-16.1/43.9$ & $6.8/55.5$ & 96/161\\
ACT & $12.8/71.4$ & $38.6/97.0$ & 97/260 & $-14.0/65.3$ & $5.2/80.6$ & 99/293\\
\hline
\multicolumn{7}{l}{$\zeta$ varying smoothly across areas}\\
National & $0.0/7.0$ & $27.5/29.1$ & 96/27 & $-22.0/22.8$ & $-0.2/7.8$ & 95/29\\
NSW & $0.7/12.4$ & $28.2/32.5$ & 94/39 & $-21.9/24.1$ & $-0.2/13.4$ & 96/42\\
Vic. & $0.2/15.5$ & $27.7/34.3$ & 95/48 & $-22.0/25.7$ & $-0.2/17.7$ & 95/52\\
Qld & $-0.3/13.7$ & $26.9/32.4$ & 96/42 & $-21.2/24.3$ & $0.9/16.0$ & 95/45\\
SA & $3.9/49.8$ & $31.1/72.0$ & 95/171 & $-20.5/48.8$ & $-0.6/55.2$ & 98/206\\
WA & $1.5/22.7$ & $29.6/42.1$ & 94/64 & $-21.4/29.0$ & $0.0/25.2$ & 95/70\\
Tas. & $3.2/69.0$ & $30.6/94.2$ & 95/249 & $-19.2/59.9$ & $2.1/73.4$ & 98/287\\
NT & $11.8/48.4$ & $39.1/79.0$ & 97/143 & $-13.8/41.6$ & $7.9/59.6$ & 96/151\\
ACT & $8.2/92.6$ & $34.6/129.8$ & 95/363 & $-19.5/86.8$ & $-1.5/102.6$ & 98/400\\
\hline
\end{tabular}
\end{table}

\section*{References}

\begin{list}{}{\leftmargin=2em \itemindent=-2em \itemsep=0pt \parsep=0pt}
\item Chipperfield, J., Brown, J., and Bell, P. (2017), ``Estimating the Count Error in the Australian Census,''
\emph{Journal of Official Statistics}, 33, 43--59. doi:10.1515/jos-2017-0003.
\item Isaki, C. T., and Fuller, W. A. (1982), ``Survey Design Under the Regression Superpopulation Model,''
\emph{Journal of the American Statistical Association}, 77, 89--96. doi:10.1080/01621459.1982.10477770.
\item Kadane, J. B., Meyer, M. M., and Tukey, J. W. (1999), ``Yule's Association Paradox and Ignored Stratum Heterogeneity in Capture--Recapture Studies,'' \emph{Journal of the American Statistical Association}, 94, 855--859. doi:10.1080/01621459.1999.10474190.
\item Kuha, J., and Skinner, C. J. (1997), ``Categorical Data Analysis and Misclassification,'' in \emph{Survey
Measurement and Process Quality}, eds. L. Lyberg, P. Biemer, M. Collins, E. de Leeuw, C. Dippo, N. Schwarz, and
D. Trewin, New York: Wiley, pp. 633--670. doi:10.1002/9781118490013.ch28.
\item Whittemore, A. S. (1978), ``Collapsibility of Multidimensional Contingency Tables,'' \emph{Journal of the Royal
Statistical Society, Series B}, 40, 328--340. doi:10.1111/j.2517-6161.1978.tb01046.x.
\item Woolf, B. (1955), ``On Estimating the Relation Between Blood Group and Disease,'' \emph{Annals of Human
Genetics}, 19, 251--253. doi:10.1111/j.1469-1809.1955.tb01348.x.
\item Zaslavsky, A. M., and Wolfgang, G. S. (1993), ``Triple-System Modeling of Census, Post-Enumeration Survey, and
Administrative-List Data,'' \emph{Journal of Business and Economic Statistics}, 11, 279--288.
doi:10.1080/07350015.1993.10509955.
\end{list}